\makeatletter\@namedef{ver@subfig.sty}{2005/06/28}\@namedef{opt@subfig.sty}{labelformat=empty}\makeatother
\PassOptionsToPackage{sort&compress}{NJDnatbib}
\let\WMbibliographystyle\bibliographystyle
\renewcommand
\documentclass[ASNA]{USG}
\usepackage{anyfontsize}

\usepackage{colortbl}
\usepackage{xcolor}

\usepackage{steinmetz}

\let\bibliographystyle\WMbibliographystyle
\makeatletter
\renewcommand\normalsize{%
  \@setfontsize\normalsize{11\@p@t}{13.6\@p@t}%
  \abovedisplayskip 10\@p@t \@plus2\@p@t \@minus0\@p@t
  \abovedisplayshortskip \z@ \@plus3\@p@t
  \belowdisplayshortskip 5\@p@t \@plus3\@p@t \@minus3\@p@t
  \belowdisplayskip \abovedisplayskip
  \let\@listi\@listI}
\makeatother
\usepackage{setspace}
\usepackage{indentfirst}

\usepackage{subcaption} 
\usepackage[capitalize,noabbrev]{cleveref}
\graphicspath{{./images/}}
\newcommand{\CapSOne}{Plug numbering, receiver channel (within that plug number), and plates layout.}
\newcommand{\CapSTwo}{Rear view of the coil.}
\newcommand{\CapSThree}{Loop wire bending molds.}
\newcommand{\CapSFour}{Small field-of-view dual-loop probe (double-probe).}
\newcommand{\CapSFive}{Dummy load board (matched probe). Views are (A) from above and (B) isometric.}
\newcommand{\CapSSix}{Anthropomorphic phantoms, average (50th) on the left and small (5th) on the right.}

\newcommand{\CapCAD}{Mechanical design showing plates and outer shell. (A)--(C) show the guiding plates adapting to different head shapes and sizes, (A) a small (5th percentile width), (B) an average (50th percentile width) and (C) a large head (95th percentile width). (D) shows the meshed plates. (E) shows the outer shell. (F) shows the convenient opening of the shell for easy head placement.}
\newcommand{\CapCoil}{Completed coil's (A) front view with the plate adjustment knobs indicated by blue arrows and neoprene gaskets indicated by the yellow arrows. (B) shows the coil connected to the scanner (additional rear view in Figure S2).}
\newcommand{\CapElec}{Electrical design. (A) Whole-head mesh plate array. (B) Dual-channel unit. (C) Dual-channel circuit diagram. The component values are available in \cref{tab:circuitcomponents}. Blue and red regions correspond to loop segmentation and dual-channel vertical feed boards, respectively. (D) Element circuit components.}
\newcommand{\CapVolunteers}{Head dimensions of human volunteers based on the blue contours of the in vivo measurements of \cref{fig:SNR_vsCoilvsHeadSize}.}
\newcommand{\CapSNR}{SNR performance comparisons. Results from a transverse slice (30 mm superior to isocenter) are shown in the purple column on the left side and from a sagittal slice (20 mm right of isocenter) are shown in the right column. The first two rows show the Head 108 and product 64 SNR maps across phantom sizes column-wise. Maps are windowed from 0 to 150 in arbitrary units of optimally combined SNR. The third row shows voxel-wise ratio maps of the two maps above them. The ratio maps are windowed from 0 to 3$\times$, centering white at 1. Mean, median, and max are reported for each SNR map (for all voxels within the blue contours) and ratio maps ($\bar{x}$ = mean, $\Tilde{x}$ = median). The fourth row contains histograms of the ratio voxels (only those within phantoms), small and large phantoms indicated in navy blue and orange, respectively.}
\newcommand{\CapGM}{SNR performance at typical cortical depths in identically positioned transverse slices across phantom sizes and coils. Mean, median, and max SNR was calculated for the voxels in the band indicated by the blue contours, and is reported in the bottom left of each map ($\bar{x}$ = mean, $\Tilde{x}$ = median). Maps are windowed from 0 to 150 in arbitrary units of optimally combined SNR. The cortical band is assumed to be from 13 to 28 mm below the outer surface of the phantom.}
\newcommand{\CapNoise}{Comparison of channel-wise noise correlation coefficients of the 108-channel coil (bottom left) and product 64-channel coil (top right), scaled to 1.}
\newcommand{\CapGfactor}{Comparison of 1/g-factor maps across acceleration factors R. Each purple box shows comparisons within a given R-factor. Under each map, its 1/g$_{mean}$ and g$_{max}$ are reported.}
\newcommand{\CapHumans}{SNR performance comparisons in the human head, by transverse slices. The columns correspond to the 64- and 108-channel coils. The rows correspond to the heads of each volunteer. All are windowed from 0 to 50 in arbitrary units of optimally combined SNR. Mean, median, and max are reported for each SNR map ($\bar{x}$ = mean, $\Tilde{x}$ = median) for all voxels within the blue contours.}
\newcommand{\CapHumansGM}{SNR performance comparisons in the human head, by transverse slices in the cortical band from the surface of the brain to a depth of 15 mm. The blue contours indicate the depth of the cortical band. The first two columns correspond to the 64- and 108-channel coils. Mean, median, and max are reported for each band ($\bar{x}$ = mean, $\Tilde{x}$ = median). All are windowed from 0 to 50 in arbitrary units of optimally combined SNR. In the third column the average SNR for 1-mm thick shells is plotted from the surface of the brain to a depth of 50 mm. The cyan regions in the SNR curves correspond to the cortical band. The rows correspond to each volunteer.}

\articletype{RESEARCH ARTICLE}%
\subarticletype{Hardware and Instrumentation}

\newcommand{\PreprintVersion}{Preprint version 1, December 29, 2026} 
\newcommand{\PreprintNotice}{Preprint. Submitted to Magnetic Resonance in Medicine. Not peer reviewed.}

\journal{\normalfont\fontsize{16}{19}\selectfont\bfseries PREPRINT}
\copyyear{2026}
\startpage{1}
\historydates{\textbf{\PreprintVersion. Not peer reviewed.}}

\usepackage{fancyhdr}
\newcommand{\PreprintHeadFoot}{%
	\fancyhf{}%
	\fancyfoot[C]{\thepage}%
	\renewcommand{\headrulewidth}{0pt}%
}
\fancypagestyle{plain}{\PreprintHeadFoot}
\AddToHook{shipout/foreground}{%
	\put(0.5\paperwidth,-8mm){\makebox(0,0)[b]{\normalfont\fontsize{10}{12}\selectfont\bfseries\PreprintNotice}}%
}
\fancypagestyle{titlepage}{\PreprintHeadFoot}
\fancypagestyle{headings}{\PreprintHeadFoot} 
\begin{document}

\title{The equitable head coil: adaptive 108-channel receive-only coil for improved 3-T MRI cortical imaging}

\author[1,2]{William Mathieu}[https://orcid.org/0000-0003-0941-9724]
\author[1]{Charbel Matta}
\author[3]{Jorge Campos Pazmi\~{n}o}
\author[4]{Evan McNabb}[https://orcid.org/0000-0002-3028-0694]
\author[5,6,7]{Marcus J. Couch}[https://orcid.org/0000-0002-2732-8941]
\author[2,3,4]{Ives R. Levesque}[https://orcid.org/0000-0002-0546-1733]
\author[1]{Milica Popovi{\'c}}
\author[2,8,9]{Reza Farivar}[https://orcid.org/0000-0002-3123-2627]

\authormark{W. MATHIEU \textsc{et al}}
\titlemark{The Equitable Head Coil}

\address[1]{\orgdiv{Department of Electrical, Computer, and Software Engineering, }\orgname{McGill University, }%
\orgaddress{\state{Quebec, }\country{Canada}}}

\address[2]{\orgdiv{Montreal General Hospital MRI Research Platform, }\orgname{Research Institute of the McGill University Health Centre, }%
\orgaddress{\state{Quebec, }\country{Canada}}}

\address[3]{\orgdiv{Medical Physics Unit, }\orgname{McGill University, }%
\orgaddress{\state{Quebec, }\country{Canada}}}

\address[4]{\orgdiv{Medical Imaging, }\orgname{McGill University Health Centre, }%
\orgaddress{\state{Quebec, }\country{Canada}}}

\address[5]{\orgdiv{McConnell Brain Imaging Centre, }\orgname{Montreal Neurological Institute and Hospital, }%
\orgaddress{\state{Quebec, }\country{Canada}}}

\address[6]{\orgdiv{Department of Neurology and Neurosurgery, }\orgname{McGill University, }%
\orgaddress{\state{Quebec, }\country{Canada}}}

\address[7]{\orgname{Siemens Healthcare Limited, }%
\orgaddress{\state{Quebec, }\country{Canada}}}

\address[8]{\orgdiv{Brain Repair and Integrative Neuroscience, }\orgname{Research Institute of the McGill University Health Centre, }%
\orgaddress{\state{Quebec, }\country{Canada}}}

\address[9]{\orgdiv{Department of Ophthalmology and Visual Sciences, }\orgname{McGill University, }%
\orgaddress{\state{Quebec, }\country{Canada}}}

\corres{Reza Farivar, Montreal General Hospital, 1650 Cedar Ave, L11.409, Montreal, QC, CA, H3G 1A4. \email{reza.farivar@mcgill.ca}}

\keywords{RF Coil | Receive-only | Phased Arrays | Head Coil | 3-T MRI}

\abstract[ABSTRACT]{\textbf{Purpose:} To assess the feasibility of improving cortical image quality across varying head geometries by employing an adaptable coil design. \textbf{Methods:} 108 elements were patterned onto 8 plates, 7 semi-flexible sub-array meshed plates (100 channels), 6 of which are movable (80 channels), and 1 rigid face plate (8 channels). The forms of the meshed plates follow the cranial bones of the head. The 108-channel size-adaptable coil was compared to a standard 64-channel product head coil. Signal-to-noise ratio (SNR), noise correlation, and acceleration performance were assessed. Anthropomorphic phantoms were constructed to represent the 5th- and 50th-percentile head sizes. Performance was validated on 3 human volunteers. \textbf{Results:} In phantom tests, average SNR at grey matter depths increased by as much as 2.65-fold and overall average SNR improved by as much as 2.9-fold. In vivo average SNR improved by +55.4\%$\pm$7.8\% (mean$\pm$SD, n = 3). Average noise correlation was 2.29\% in the adaptive coil compared to 8.35\% in the product coil. In acceleration tests, the designed coil was approximately one R-factor ahead of the product's performance. For further comparison, the 1/g$_{mean}$ was 0.905 at R=$4 \times 4$ while the product's was 0.917 at R=$3 \times 3$. \textbf{Conclusion:} This 108-channel coil shows that improvements in cortical imaging can be achieved in the mature 3-T field imaging domain. It also demonstrates an avenue for improved equity in imaging through an anatomy-adaptive design.}

\maketitle
\setlength{\parindent}{2em}


\section{Introduction}\label{sec1}
Head MRIs account for 21--37\% of all scans \cite{nhse_brainscans_2025,sharpe_mriusagehead_2013}, and despite significant size and shape variability in heads, the standard head scan is most often performed with a one-size-fits-all rigid RF coil. This is due to the two following strategies:

\par First, coils are designed for the worst case sizes, that being the largest heads. For instance, clinically approved coils are designed to accommodate heads up to approximately the 95th--98th percentile \cite{Kiel_MassivelyParallelArrays_2013, Keil_64ch_2013}, while only approximating head shape \cite{Keil_64ch_2013,Wiggins_32chSoccerball_2006,Wiggins_96ch3T_2009}. Given that Signal-to-Noise Ratio (SNR) decreases with increasing distance between the sample and coil \cite{hayes_OGDepthPlot_1985, Wiggins_32chSoccerball_2006, Kiel_MassivelyParallelArrays_2013,Boskamp_CoilNoiseLoadDistance_2005}, most heads are imaged at sub-optimal SNR, where the smallest heads experience the worst-case scenario \cite{Kiel_SizeOptimized32chPediatricArrays_2011,Ghotra_SizeAdaptive32chInfant_2021,Nibardo2018sizeadapt13neonate,yazdanbakhsh2025sizeAdapt7T}.  It can be appreciated that individuals with smaller bodies and therefore heads suffer poorer SNR in current MRI coils \cite{Keil_64ch_2013}.
\par Second, coil designers favor adequate performance across heads by impedance matching a coil to a single average load \cite{Kiel_MassivelyParallelArrays_2013,Corea_ScreenPrintedFlexCoils_2016, Hardy_IntersubjectSparams7T_2022}; however, given the significant differences in head shapes, such as those documented between heads of east-Asian and Caucasian persons \cite{Ball_ChineseCaucasianHeadShapes_2010, Tang_ChineseBrainAtlas_2010,Liang_Chinese2020Atlas_2015}, as well as the significant differences in head sizes (circumferences for instance ranging from 547 mm to 604 mm for the 5th to 95th percentiles, respectively, among males, and from 527 mm to 585 mm for the 5th to 95th percentiles, respectively, among females \cite{Zhuang_NIOSHHeadFaceSurvey_2005}), the single load approach means non-optimal matching that degrades SNR for a large share of individuals \cite{Sohn_AutoTuneMatchHeadCoil_2015, Avdievich_MismatchTightFit94T_2017}. 

\par Despite these clear gaps, to date no study has measured the impact head variability has on SNR in human heads -- the amount of SNR degradation and its effect on image quality. In phantoms this SNR variability has been demonstrated \cite{Keil_64ch_2013,mathieu_SNRvarFrontal_2024}.

\par The variability problem is particularly relevant in the domain of pediatric imaging, given the imperative of detecting neurological features early on in the human development. Due to the constraints and one-size-fits-all model of the existing hardware, for the heads of very young patients, typically significantly smaller than the adult-sized, the images suffer deterioration in quality. Keil et al. developed a set of five 32-channel phased-array coils in rigid housings, one for each age/size band \cite{Kiel_SizeOptimized32chPediatricArrays_2011}. By optimizing the shape of their coils, they were able to obtain 1.7 to 3.6-fold increases in SNR and improved acceleration performance. This early work showed the importance of adapting coil size to pediatric patients. 
\par More recent work has emphasized size-adaptability—Lopez Rios et al. designed a size-adaptive 13-channel coil, where each loop was on a separate rigid segment, and the segments were distributed evenly around the circumference of the head \cite{Nibardo2018sizeadapt13neonate}. The authors reported that shifts in the loops (to account for different head sizes) did cause changes in decoupling, but that this was compensated for by preamplifier decoupling. Ghotra et al. designed a size-adaptive coil with 32 channels split into three rigid segments—one movable on each side of the head and one fixed posterior \cite{Ghotra_SizeAdaptive32chInfant_2021}. While the coils in each segment could be decoupled geometrically, preamplifier decoupling was used to reduce mutual inductance between loops of adjacent (but separate) coil segments. 
\par Yazdanbakhsh et al. took a similar approach and designed a size-adaptive 32-channel array for pediatric imaging at 7~T, using a unique design whereby 32 receive elements were distributed across five adjustable rigid segments \cite{yazdanbakhsh2025sizeAdapt7T}. Resizing the coil did shift the overlap between the edge loops, but the impact of residual coupling was tolerable. 
\par In all previous studies, resizing the array to better fit the head had the expected effect of improving the SNR and acceleration performance. But some aspects of such designs make them difficult to generalize to denser arrays. While denser arrays are valuable for increasing image acceleration, they require smaller loops that would need to sit close to or on the head to provide improvements in SNR. Prior designs used rigid segments that would force small loops away from the head where they could provide their full SNR gain. 
\par Importantly, prior work has focused mostly on size-adaptability (rigid moving sections to adjust to size) and not as much on shape-adaptability (flexible sections that better conform to the shape of the head). This problem affects all head MR images, adult and pediatric, although only the pediatric domain has been the main focus of prior work.

\par There have been a number of flexible and size changing coils leading up to this work that have shown great potential to conform to complex shapes \cite{Corea_ScreenPrintedFlexCoils_2016,Mehmann_LiquidMetalCoils_2019,Port_WearableElastomerCoils_2021,Nohava_FlexibleCoaxialCoil_2021,Chen_2025_24ChFlexible3T,Zhang_TrellisSizeAdaptable_2019}, but may not be optimal when aiming for maximal SNR or high channel counts. Hybrid designs, combining flexible and rigid components, have also been demonstrated \cite{Frass_hybridflexible23ch3T_2018,Gruber_AdaptiveKnee_2020}. These designs may not be ideal for heads as stability, quality factor, and channel density take a hit. Our group has also presented aspects of the coil presented here that touch on flexibility and size adaptability \cite{mathieu_128ISMRM_2023,mathieu_BowingCoils_2021,mathieu_ISMRMequitable104_2025,mathieu_Occ18_2024,mathieu_PFCcoil_2024,mathieu_phdthesis_2025}. 

\par Head shape is heavily defined by the eight cranial bones, of which six plates form the cranial vault. The size and shape of these six plates therefore describe all the variations in human head geometries. Thus, an effective way to overcome shape- and size-induced variations in image quality is for the coil to adapt to these six plates—this is the first principle behind the design presented here. The second principle was mechanical deformability, which made the coil segments conform to any head shape or size, in order to keep all small elements close to the head.

\par With these principles in mind, we present a dense 108-channel size-adaptable, semi-flexible receive-only head RF coil. It marks the first size-adaptable adult head coil based on semi-flexible and moving plates, and the first with 108 channels at 3~T. The design overcomes a number of electromechanical challenges such as placement of semi-flexible arrays on the surface of the scalp for different head shapes, while maintaining critical overlap. This results in improvements in head imaging at field strengths used in standard clinical imaging, such as 3~T.


\section{Methods}\label{sec2}
\begin{figure*}[t]
    \centering
    \begin{subfigure}{0.32\textwidth}
        \centering
        \includegraphics[width=1\textwidth]{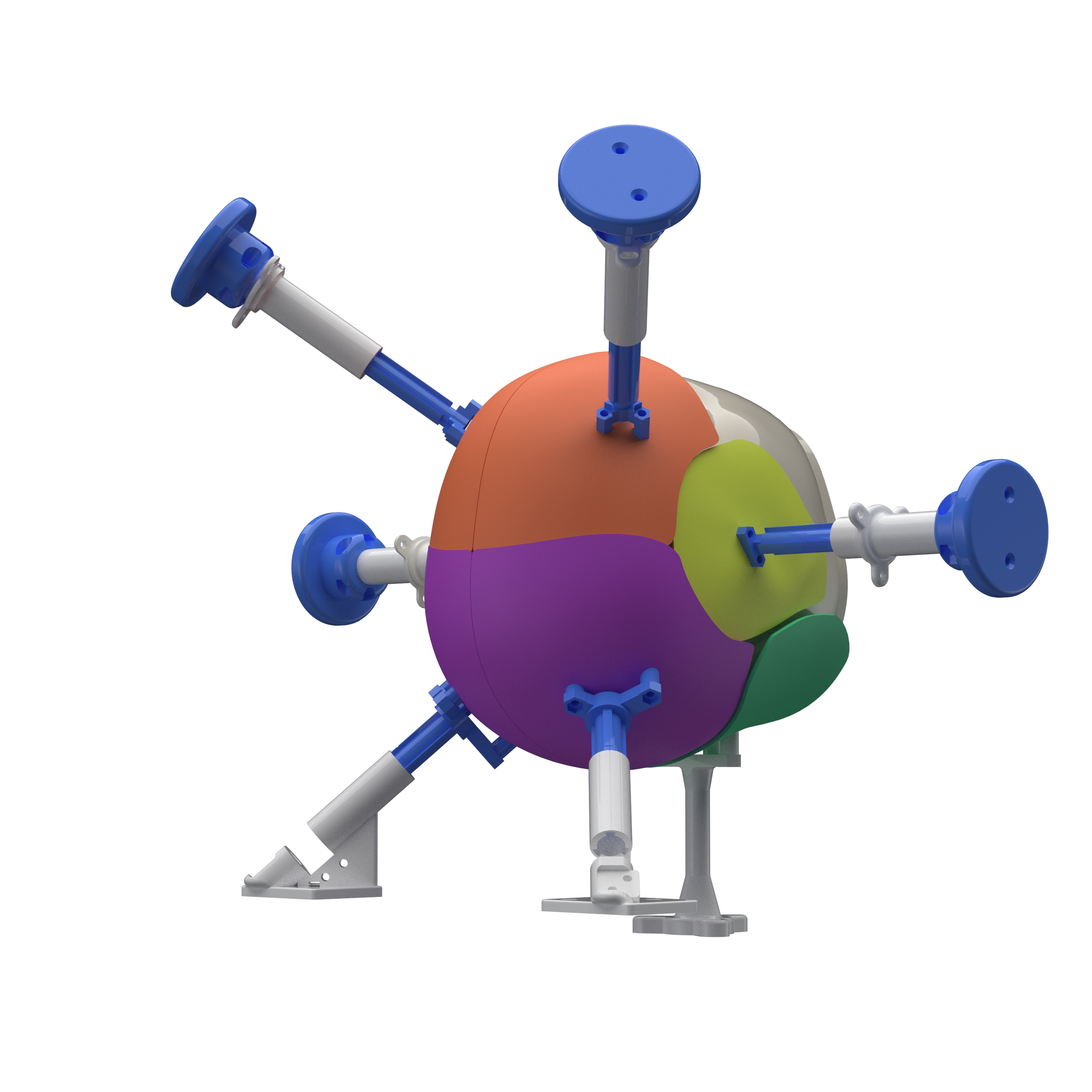}
        \caption{}
        \label{subfig:PlatesPistonsPhantom5th}
    \end{subfigure}%
    \begin{subfigure}{0.32\textwidth}
        \centering
        \includegraphics[width=1\textwidth]{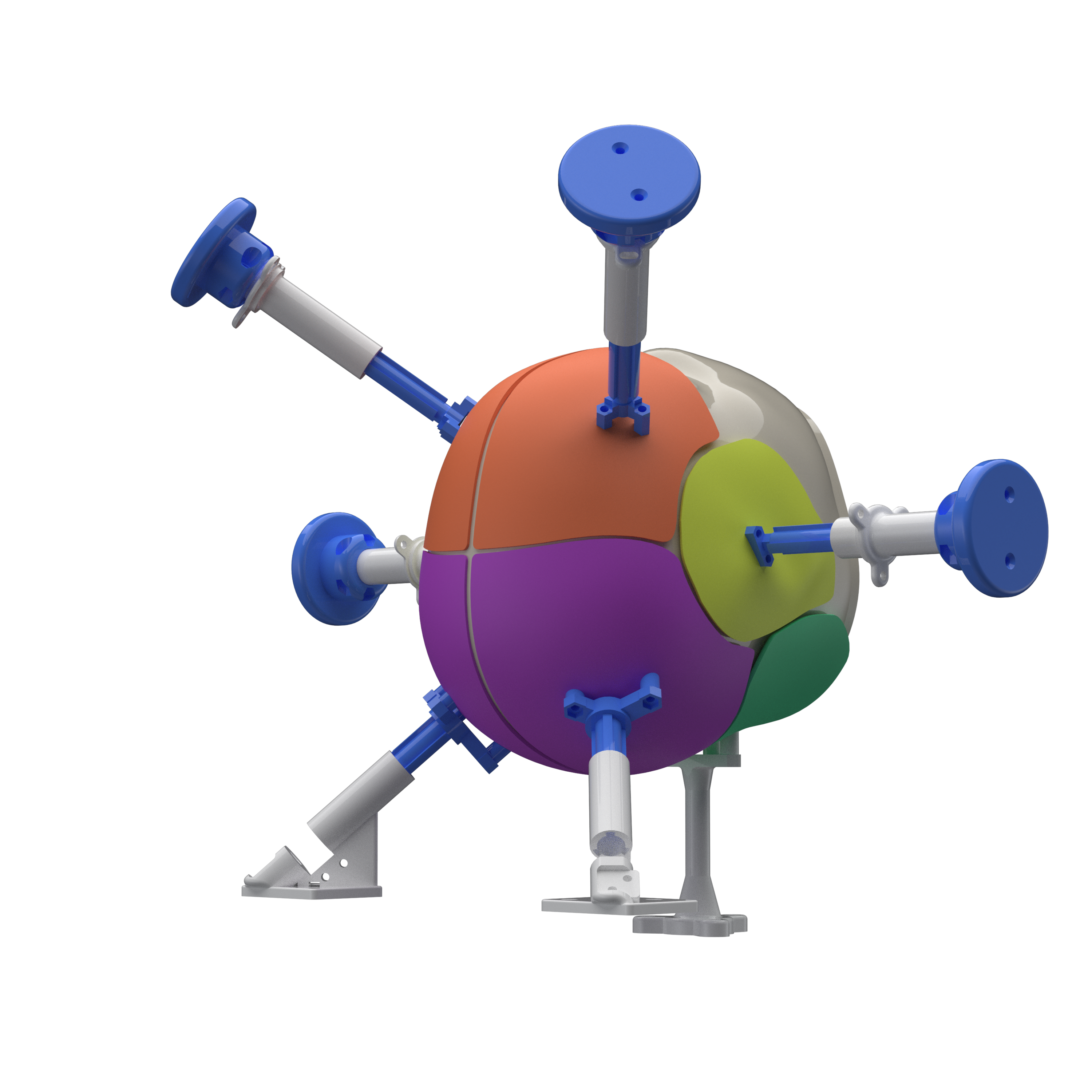}
        \caption{}
        \label{subfig:PlatesPistonsPhantom50th}
    \end{subfigure}
    \begin{subfigure}{0.32\textwidth}
        \centering
        \includegraphics[width=1\textwidth]{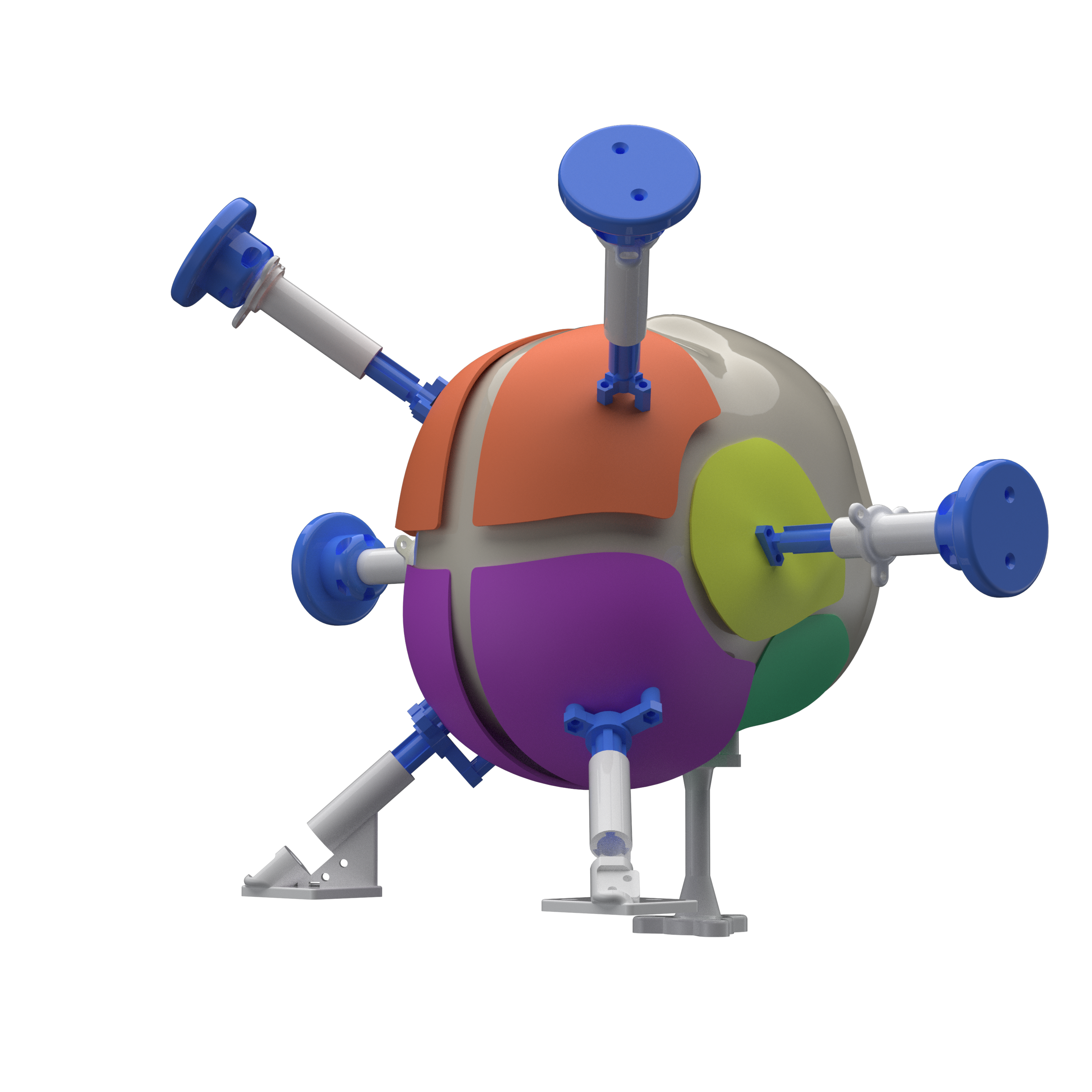}
        \caption{}
        \label{subfig:PlatesPistonsPhantom95th}
    \end{subfigure}
    \begin{subfigure}{0.32\textwidth}
        \centering
        \includegraphics[width=1\textwidth]{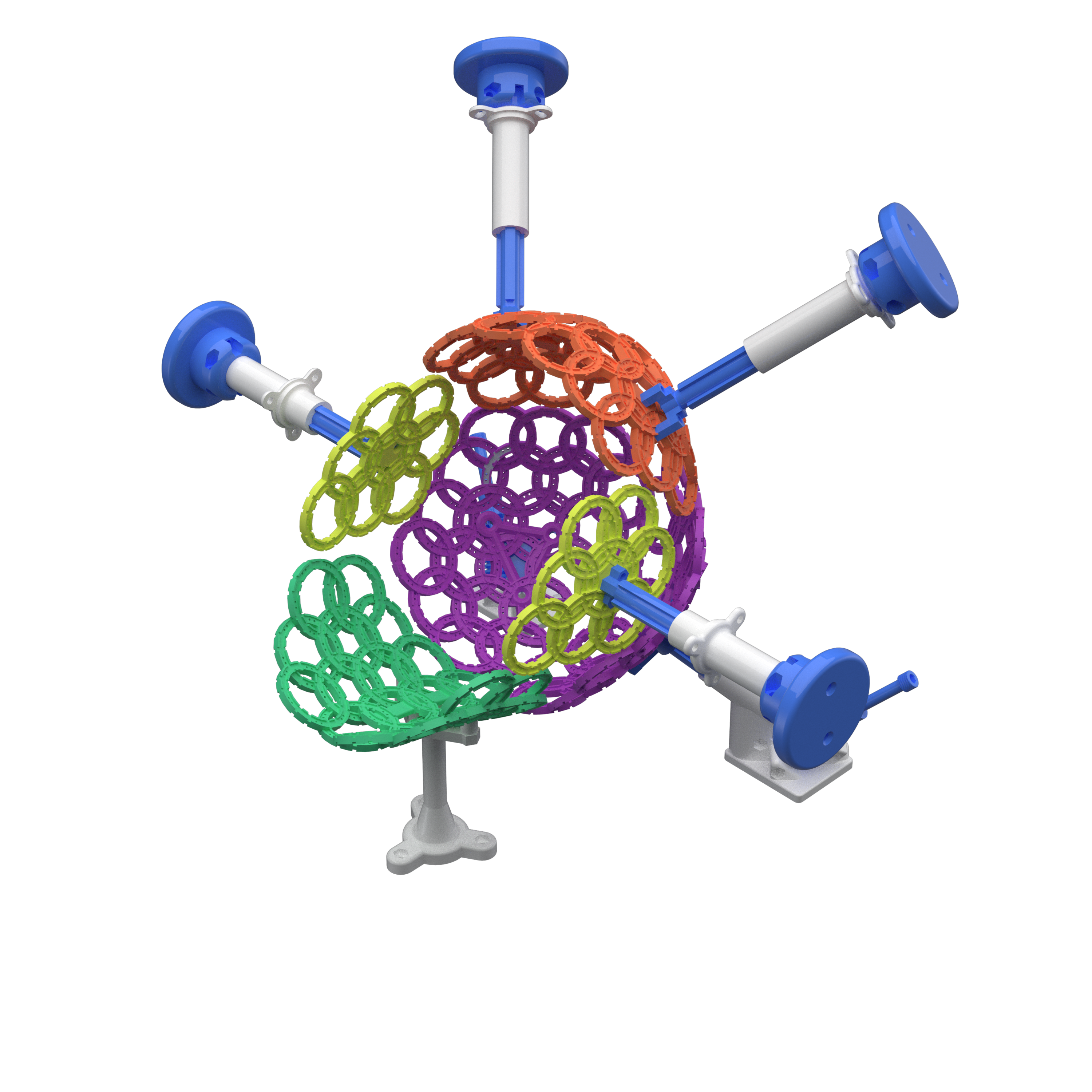}
        \caption{}
        \label{subfig:CAD1_V17_square_meshplates_plates-pistons-knobs_Camera_iso}
    \end{subfigure}%
    \begin{subfigure}{0.32\textwidth}
        \centering
        \includegraphics[width=1\textwidth]{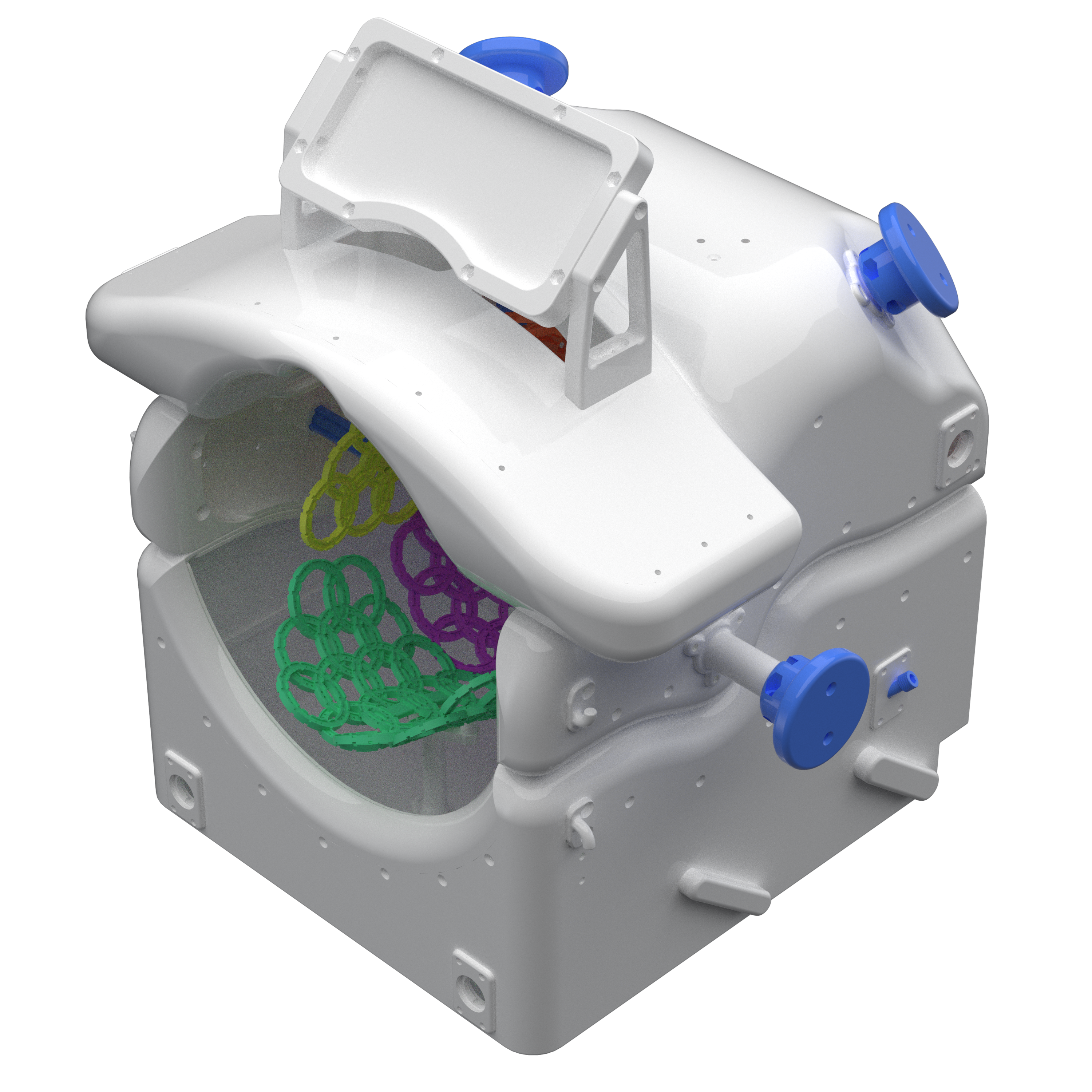}
        \caption{}
        \label{subfig:CAD2_V17_square_meshplates_Camera_iso}
    \end{subfigure}
    \begin{subfigure}{0.32\textwidth}
        \centering
        \includegraphics[width=0.75\textwidth]{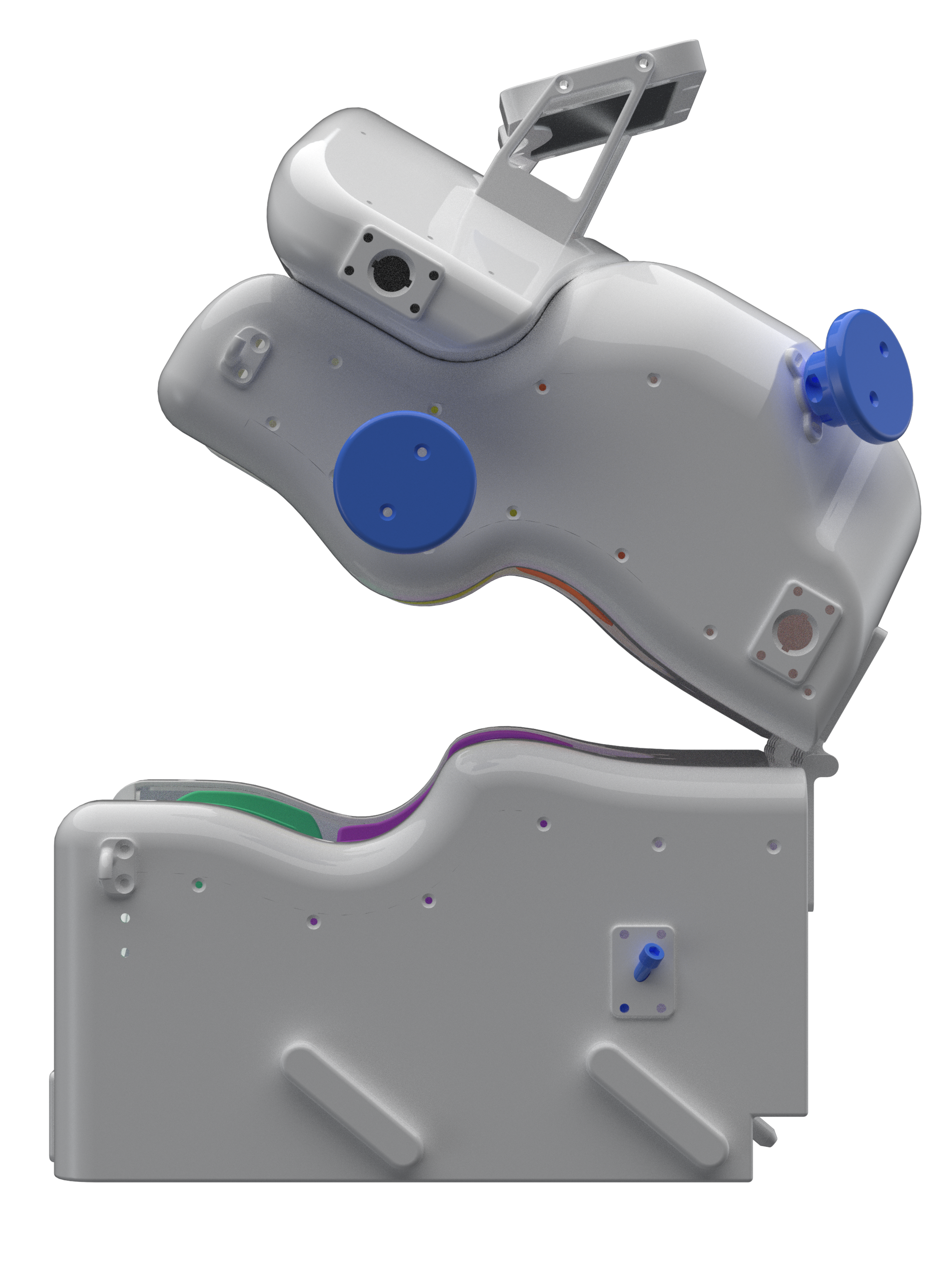}
        \caption{}
        \label{subfig:CAD3_V17_openedclosed2_Camera_side_open}
    \end{subfigure}
    \caption{\CapCAD}
    \label{fig:cad}
\end{figure*}

\begin{figure*}[t]
    \centering
    \begin{subfigure}{0.44\textwidth}
        \centering
        \includegraphics[width=1\textwidth]{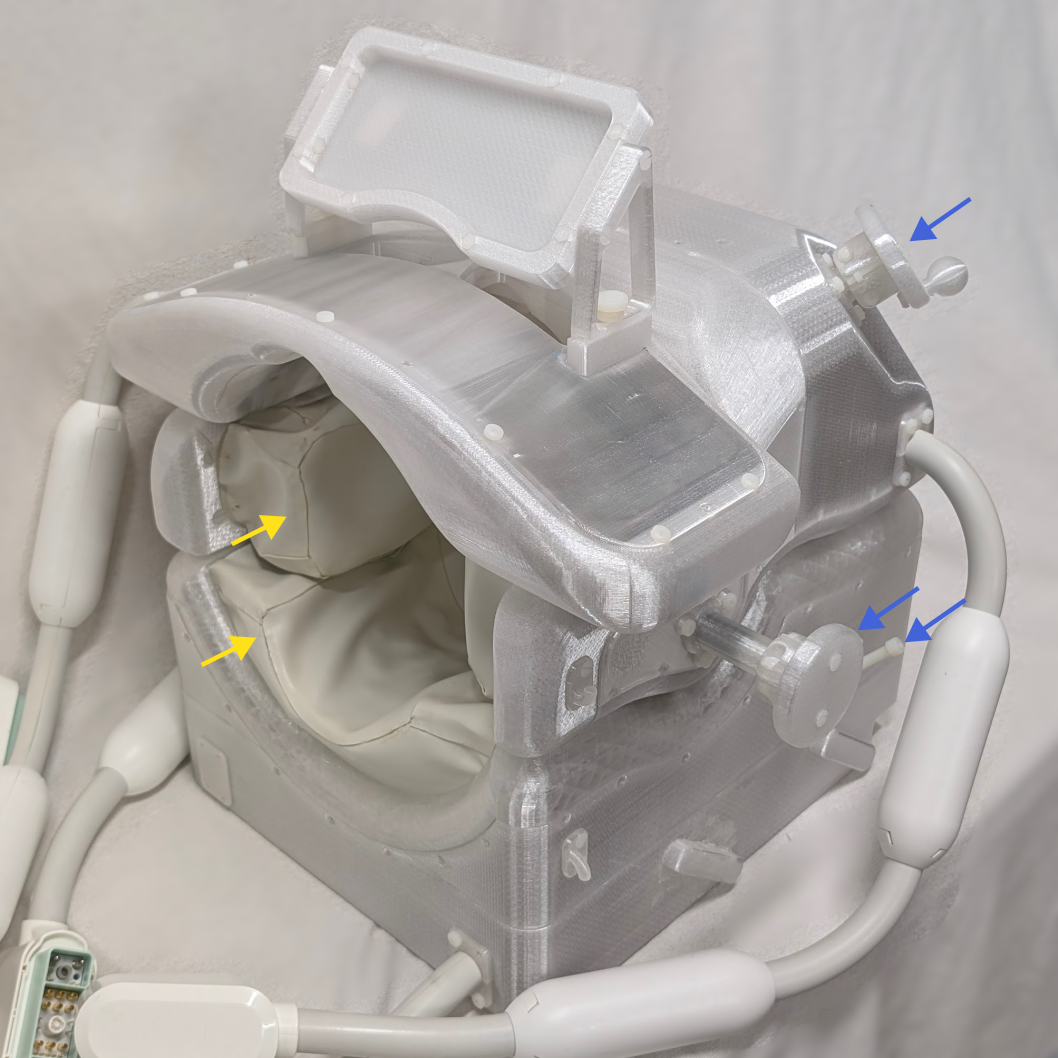}
        \caption{}
        \label{subfig:CompletedCoilOnTrolley}
    \end{subfigure}
    \hfill
    \begin{subfigure}{0.55\textwidth}
        \centering
        \includegraphics[width=1\textwidth]{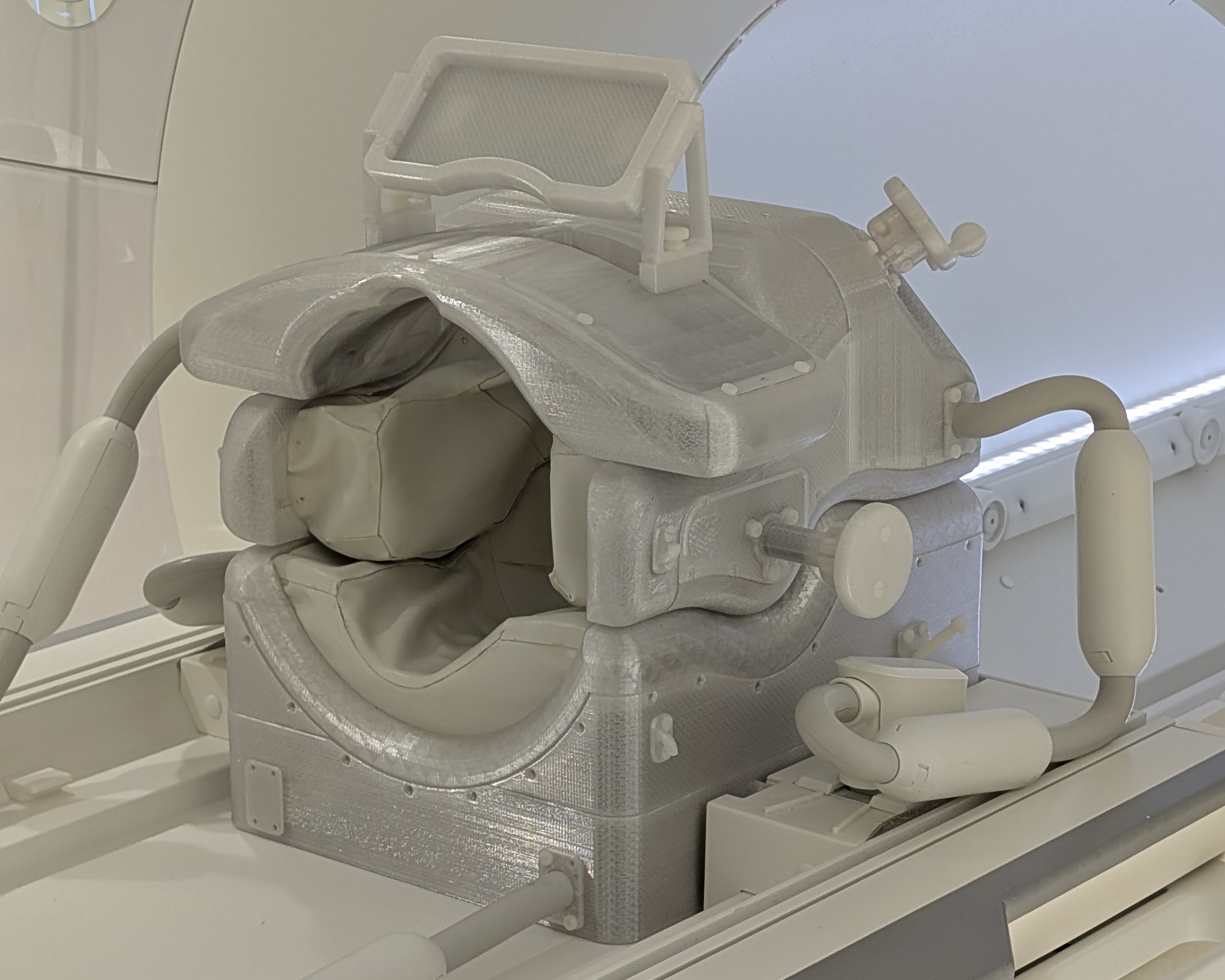}
        \caption{}
        \label{supfig:CoilInScanner}
    \end{subfigure}
    \caption{\CapCoil}
    \label{CompletedCoil}
\end{figure*}
The guiding objective in the proposed design is to maximize SNR in any human brain image. Smaller loop diameters produce higher SNR over a smaller volume near the coil \cite{hayes_OGDepthPlot_1985}, and, as a consequence, their proximity to the sample is critical. Theoretically, a custom-designed coil for a specific individual with perfect efficiency should yield optimal intrinsic SNR \cite{Ocali_uiSNR_1998}, but only for the said individual. As the custom-design for each patient is clearly not feasible, the approach of adaptable design was adopted.

\subsection{Mechanical Design and Construction}
The shape and position of the bones in the cranial vault were the starting point for our adaptable design. Looking at the pieces that make up the skull inspired an efficient way of handling variation between humans. We hypothesize that since the centers of the cranial bones ossify early in development \cite{Flaherty_centralossification_2016}, they have less variation compared to the cranial sutures where most of the cranial vault growth happens \cite{morriss_mostbonegrowthsuture_2005}. Therefore, dividing the array along the cranial bones was the obvious choice to ensure optimal size-adaptability. 
\par An average head surface was generated from an atlas by the International Consortium for Brain Mapping \cite{mazziotta_ICBMatlas_2001}. The surface was segmented to form 7 plates that approximated the cranial bones that make up the cranial vault. The frontal bone was cut in half to form the frontal left and right plates (initialed FL, FR), the sphenoid and temporal bones were combined on each side of the head to form the left and right ear plates (EL, ER), the parietal bones formed the left and right parietal plates (PL, PR) and the occipital bone translated to the occipital plate (OC). The resulting plates are shown in \cref{subfig:PlatesPistonsPhantom5th,subfig:PlatesPistonsPhantom50th,subfig:PlatesPistonsPhantom95th}, orange indicating plates FL and FR; yellow, EL and ER; purple, PL and PR; and green, OC (additional layout and connections information is included in Figure S1). 

\par The boundaries of the plates do not perfectly follow those of bones. This is partially due to some re-adjustments based on the tiling of the coil elements. If an element was close to the boundary but was intersected by it, the boundary was moved to accommodate it. This was done to increase the number of whole loops to improve channel count, coverage, and signal uniformity.
\par The plates were converted into meshes composed of individual loops placed tangent to the inner surface of the plates and overlapping their neighbors by 25\% (approximate critical overlap, fine-tuned during wire placement), following the truncated icosahedron design introduced by Wiggins et al. for large receive arrays \cite{Wiggins_32chSoccerball_2006, Wiggins_ShapedCoilArray_2007, Wiggins_96ch3T_2009}. The resulting meshed plates are shown in \cref{subfig:CAD1_V17_square_meshplates_plates-pistons-knobs_Camera_iso}. 
\par Plate position adjustment was achieved by connecting each plate to threaded pistons, seen in blue and white in \cref{subfig:PlatesPistonsPhantom5th,subfig:PlatesPistonsPhantom50th,subfig:PlatesPistonsPhantom95th,subfig:CAD1_V17_square_meshplates_plates-pistons-knobs_Camera_iso}. An operator turns one of the blue knobs which draws in the blue part of the piston which is itself attached to a plate (the white part of the piston is fixed to the static outer shell of the coil). Six of the seven plates are adjustable; the occipital plate is static to establish a mechanical reference point.
\par \cref{subfig:PlatesPistonsPhantom5th,subfig:PlatesPistonsPhantom50th,subfig:PlatesPistonsPhantom95th} show the plates adjusted to heads with widths representative of the 5th, 50th, and 95th percentiles, respectively, for all genders based on a US Army dataset \cite{gordon_USArmyAnthropomorphicSurvey_2014}. 
\par Plates were 3D-printed in orange TPU (NinjaFlex Cheetah 95A, NinjaTex, Lititz, PA, USA). They have approximately the flexibility of a bicycle tire, sufficiently flexible to conform to variations in curvature across individuals while limiting unnecessary movement.
\par Several iterations of the outer shell's design were explored to achieve the best balance of performance, user friendliness, comfort and safety (earlier designs are available in previous publications \cite{mathieu_BowingCoils_2021,mathieu_Occ18_2024,mathieu_phdthesis_2025,mathieu_ISMRMequitable104_2025}). The final design is shown in \cref{subfig:CAD2_V17_square_meshplates_Camera_iso}. The initial prototype was a single box with a circular hole to insert the head. It was difficult for a participant to position their head inside the coil without severely deforming the plates and pistons and without discomfort. This prototype was superseded by a clamshell design: a posterior half that remains static by mating with the standard Siemens Prisma patient table and an anterior half that pivots on hinges. The posterior half contains the occipital and parietal plates while the anterior half contains the ear and frontal plates. The placement of the cut was driven by the boundaries of the plates (as seen in \cref{subfig:CAD3_V17_openedclosed2_Camera_side_open}). The entire shell was 3D-printed in non-pigmented PETG (EconoFil™ Standard PETG Transparent 1.75 mm, filaments.ca, Mississauga, ON, Canada).
\par Once a participant is positioned in the coil, the anterior half can be lowered and the two halves are held together by elastic bands, allowing for adjustments of the plates using the knobs (highlighted blue) in the cases of the frontal and ear plates, or the blue plastic hex bolts in the cases of the parietal plates.
\par A mirror (for visual tasks), adjustable along the z-axis (SI direction), is placed at the top of the coil.
The mirror sits on a rigid, static, and removable face plate, containing 8 larger loops. The face plate ensures coverage of the face for better head registration and improves central SNR.
\par The design also features neoprene gaskets (indicated by the yellow arrows in \cref{subfig:CompletedCoilOnTrolley}) that completely encapsulate the inside of the coil, for electrical isolation and mitigation of fluid ingress. The completed coil is seen plugged into the scanner's patient table in \cref{supfig:CoilInScanner}.
\par Proprietary parts (Siemens Healthineers) were integrated into the design. These included low-noise converters (LNC) for pre-amplification and mixing, plug and cable assemblies containing cable traps, and coil identification boards. The head of the table can provide up to 96 channels, however due to hardware constraints 80 were used; therefore, spine coil parts were combined with test boxes to create extension cables for connection to the additional 28 channels provided by the foot of the table. The bottom of the shell was designed to slide diagonally into the scanner's table similarly to the product coils.

\subsection{Coil Electronics}
\begin{figure*}[t]
    \centering
    \begin{subfigure}{0.49\linewidth}
        \centering
        \includegraphics[width=1\linewidth]{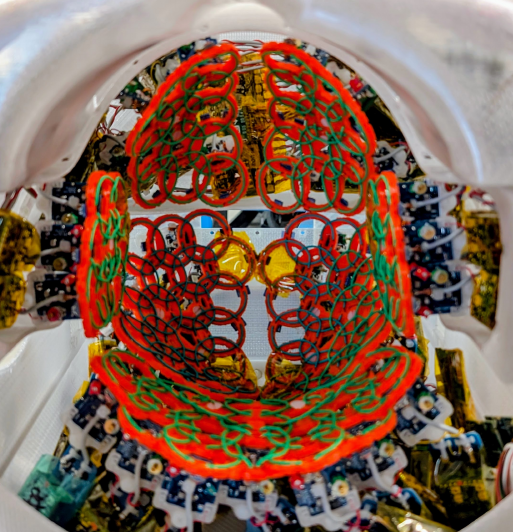}
        \caption{}
        \label{fig:Methods_Elec1}
    \end{subfigure}%
    \hfill
    \begin{subfigure}{0.49\linewidth}
        \centering
        \includegraphics[width=1\linewidth]{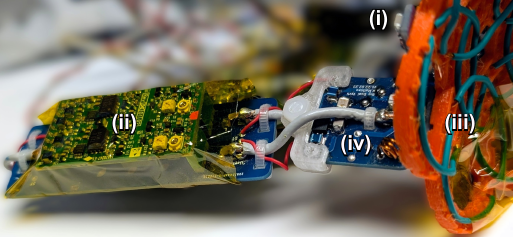}
        \caption{}
        \label{fig:Methods_Elec2}
    \end{subfigure}%
    \vspace{0.5cm} 
    \begin{subfigure}{0.49\linewidth}
        \centering
        \includegraphics[width=1\linewidth]{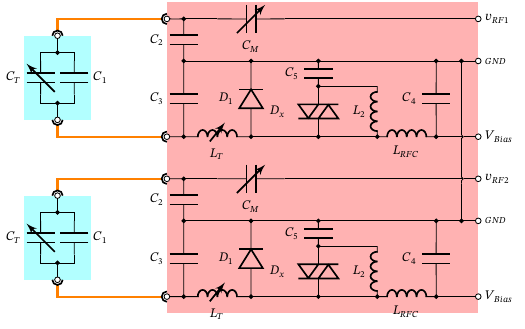}
        \caption{}
        \label{fig:ElementCircuitDiagram}
    \end{subfigure}%
    \hfill
    \begin{subfigure}{0.49\linewidth}
        \centering
        \small 
        \begin{tabular*}{\columnwidth}{@{\extracolsep\fill}lll@{\extracolsep\fill}}
            \toprule
            \textbf{Name} & \textbf{Value} & \textbf{Series/Model and Manu.} \\
                \midrule
                \textbf{C$_1$} & 33 pF & ser. 111122K, Knowles Syfer \\
                \textbf{C$_T$} & 5.5--20 pF & ser. SGC3, Sprague-Goodman \\
                \textbf{C$_{2,3}$} & 47 pF & ser. 111122K, Knowles Syfer \\
                \textbf{L$_T$} & 26--34 nH & ser. 164, Coilcraft Inc. \\
                \textbf{C$_M\dagger$} & 8--30 pF & ser. SGC3, Sprague-Goodman \\
                \textbf{D$_{1}$} & PIN Diode & MA4P7470F1072T, MACOM \\
                \textbf{C$_{5}$} & 180 pF & ser. 111122K, Knowles Syfer \\
                \textbf{D$_{x}$} & Cross Diodes & MADP011048TR3000, MACOM \\
                \textbf{L$_{2,RFC}\ddagger$} & 1 $\mu$H & ser. LQW2, Murata Elec. \\
                \textbf{C$_{4}$} & 1 nF & ser. 111122K, Knowles Syfer \\
            \bottomrule
        \end{tabular*}
        \begin{tablenotes}
        \item[$^\dagger$] Also used 2.5--22 pF, ser. BFC2 808, Vishay
        \item[$^\ddagger$] Also used 2.7 $\mu$H, same series
        \end{tablenotes}
        \caption{}
        \label{tab:circuitcomponents}
    \end{subfigure}
    \caption{\CapElec}
    \label{fig:elec}
\end{figure*}
All 100 semi-flexible element loops are approximately 36 mm in diameter and constructed with 20-AWG polyimide-coated OFHC copper magnet wire (SML-240, MWS, Oxnard, CA, USA). There are 8 larger loops (non-circular) in the rigid face plate which use the same materials as the other 100. Shrink tubing was added to the loops to avoid shorting between loops as polyimide is prone to cracking over time. The polyimide coating also reduces surface oxidation of the copper which may increase impedance (as most of the current travels along the surface of the wires due to the skin effect). 3D printed press molds were used to ensure loop shape and diameter uniformity and speed up construction (see Figure S3). Loops are seen in green in \cref{fig:Methods_Elec1} and \cref{fig:Methods_Elec2}(iii). The loops are placed on the inner surface of the plates to ensure minimal distance to the scalp. They pass through predefined holes in the plates to connect to the vertical detuning/matching boards (seen in \cref{fig:Methods_Elec2}(iv)) and the segmentation capacitor boards (\cref{fig:Methods_Elec2}(i)). Each vertical board services two loops. The signals leave the board via flexible coaxial cables (grey, G\_02232-09, Huber+Suhner AG, Herisau, Switzerland), whose lengths were carefully adjusted (50--60~mm) to achieve optimal preamplifier decoupling. They connect to daughter boards that route the signal into the LNCs (\cref{fig:Methods_Elec2}(ii)), mix the signals for transmission down a single coaxial cable and connect to the plug assemblies that plug into the patient table.
\par The circuit of a pair of elements is shown in Figure \ref{fig:ElementCircuitDiagram}. Its topology is almost identical to that presented by Etzel et al. \cite{Etzel_Accel64chCardiac_2021}. Connections to the LNCs and plugs are not shown for conciseness. The light blue regions refer to the components on the segmentation boards, and the red region refers to those on the vertical detune/matching boards. 
\par The electrical components used are summarized in \cref{tab:circuitcomponents}. Capacitors $C_1$, $C_T$, $C_2$, and $C_3$ are all involved in tuning. $C_2$ and primarily $C_M$ are responsible for matching. $C_3$ and $L_T$ with $D_1$ form the active detuning quench circuit; $C_3$ and $L_T$ were adjusted to resonate at the Larmor frequency. $C_T$, $C_M$, and $L_T$ are trimmers. The anti-parallel diode $D_x$, assisted by $C_5$ and $L_2$, passively detunes when presented with a large voltage in such cases as a $D_1$ malfunction. $C_5$ stops the DC bias from grounding during normal operation, while also cancelling some of the inductance added by the additional trace in the larger passive detune quenching loop (formed by $C_3$, $L_T$ and $D_x$). $L_2$ ensures that $D_x$ is not detuned by $V_{Bias}$. $L_{RFC}$ is an RF choke, preventing RF leakage into $V_{Bias}$. $C_4$ acts as a high-pass filter for high-frequency noise and interference rejection.
\par Standard coil construction methods \cite{Kiel_MassivelyParallelArrays_2013} were used to ensure correct tuning, matching, detuning, critical overlap decoupling and preamplifier decoupling; details are available in \cite{mathieu_phdthesis_2025}. A vector network analyzer (Planar 304/1 two-port VNA, Copper
Mountain Technologies, Indianapolis, IN, USA) measuring scattering parameters and a standard DC power supply were used to perform all bench-top adjustments and testing. For more accurate $S_{21}$ measurements of the relatively small-diameter elements, a custom double probe with a small field-of-view was built (see Figure S4). Quality factor ratios ($Q_U$/$Q_L$) and isolation of the active detuning were measured using the double probe. A custom matched probe was also built (see Figure S5); it replaces an LNC and contains two matching pi-networks and a switch that allows selection of a single channel for measurement.

\subsection{MRI experiments}
MRI experiments were run on a 3-T MRI system (MAGNETOM Prisma, Siemens Healthineers AG, Forchheim, Germany) at the Montreal General Hospital's MRI Research Platform. All human imaging was done with the approval of McGill University's research ethics board and with the informed consent of the volunteers. Imaging was aided by the \texttt{SNRMaps} sequence and reconstruction package (IceMGHCoilArrayReconUtil), an Image-Calculation-Environment (ICE) package provided by J. R. Polimeni and L. L. Wald at the A. A. Martinos Center for Biomedical Imaging (MGH Department of Radiology, Harvard Medical School). The sequence package runs a Gradient Echo (GRE) imaging sequence with the following parameters: echo time (TE) = 6 ms, repetition time (TR) = 30 ms, field-of-view (FOV) = 224 mm $\times$ 224 mm, voxel size = 0.5 mm $\times$ 0.5 mm, slice-thickness = 5 mm, orientation = transverse, readout bandwidth (BW) = 395 Hz/pixel, averages = 4, and flip angle (FA) = $10^\circ$. For our purposes, the image reconstruction package outputs SNR maps (single slice) using optimal (noise-weighted) and root-sum-of-squares coil combination, G-factor maps ($R=2$ to $8$, and all integer combinations of $R=2\times2$ to $4\times4$), and noise covariance matrices. 
\par All comparison tests were performed against a vendor-provided 64-channel head/neck coil (Siemens Healthineers). Noise performance was assessed by comparing channel noise correlation coefficients. Acceleration performance was assessed by comparing g-factor maps. Both are outputted in DICOM format by \texttt{SNRMaps}.  Phantom tests used two custom-built anthropomorphic head phantoms. Both had the same shape but were scaled to represent approximately the 5th percentile of female head widths and the 50th percentile of male head widths, respectively, based on an anthropometric study conducted in the USA (7435 males and 3922 females) \cite{gordon_USArmyAnthropomorphicSurvey_2014}. The head surfaces were thickened to create 2-mm shells; a cut was performed at the base of the neck to create a lid and both parts were 3D-printed in PLA. Their inside surfaces were sealed with a rubberized spray (Flex Seal Spray, Swift Response LLC, FL, USA). Commercial PVC plumbing parts (IPEX USA LLC, NC, USA) were used to create a valve (pictured in Figure S6). Both were filled with the same lab made solution of 1.25 g NiSO$_4$(H$_2$O)$_6$ + 4.75 g NaCl per 1000 g of distilled H$_2$O.
\par In vivo experiments were conducted with the help of 3 healthy volunteers (1 female, 2 male: aged 21--49 years). Dimensions of their heads are reported in \cref{tab:subjects}. These were measured from the blue edge contours of the in vivo transverse SNR measurements. Cephalic index is width/length $\times100$.

\begin{table}[!t]
\centering
\caption{\CapVolunteers \label{tab:subjects}}
\begin{tabular}{@{}lccccccc@{}}
\toprule
 & Sex & Age & Length & Width & Cephalic & Area & Outline \\
 &     & (years) & (mm) & (mm) & index & (cm\textsuperscript{2}) & (mm) \\
\midrule
Subject 1 & M & 21 & 187 & 161 & 86 & 240 & 582 \\
Subject 2 & M & 49 & 209 & 168 & 80 & 281 & 636 \\
Subject 3 & F & 23 & 188 & 173 & 92 & 257 & 605 \\
\bottomrule
\end{tabular}
\end{table}

\par SNR maps were masked by applying an edge detection algorithm, reported statistics (average, median, and max) were of the masked voxels. Blue outlines show the positions of the masks. Reported ratio gains are the ratios of the SNR means. For ratio maps, the product coil's map is aligned to the 108-channel coil's map and ratio is computed voxel-wise ($\bar{x}$ = mean, $\Tilde{x}$ = median are computed after the voxel-wise ratios are computed). We define the cortical band as being from 0 to 15 mm from the surface of the brain (grey matter being approximately 2.5 mm thick and sulci depth being approximately 10--15 mm) \cite{fischl_cortexthickness_2000,kochunov_sulcaldepth_2005}. The surface of the brain was defined as 0.5 mm inside the edge that was detected to prevent partial-volume effects.
In phantoms a cortical band, starting at a depth of 13 mm \cite{lu_scalptoGM_2019,naftalovich_maxGMdepth_2022} and spanning 15 mm, was defined to illustrate best case performance.


\section{Results}\label{sec3}
\begin{figure*}[t]
    \centerline{\includegraphics[width=\textwidth]{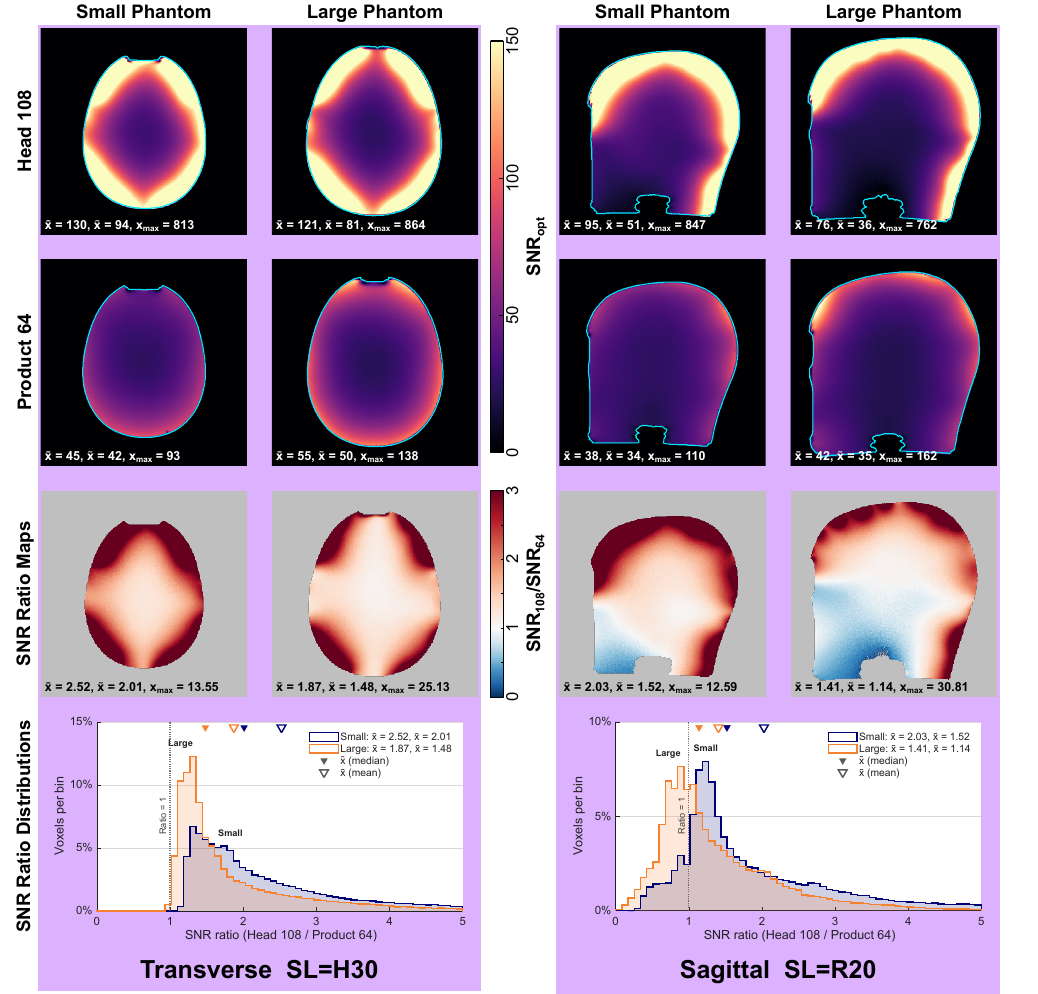}}
    \caption{\CapSNR}
    \label{fig:SNR_Comparison_all}
\end{figure*}

\subsection{Bench measurements}
Quality factor ratios measured on 40 channels yielded a median of 1.56 (range 1.26--1.94, $n = 40$). Isolation of the active detuning was also measured on all 108 channels; the median was 37~dB (range 23--51~dB, $n = 108$).

\subsection{Imaging performance}
\begin{figure}[t]
    \centering
    \includegraphics[width=0.6\linewidth]{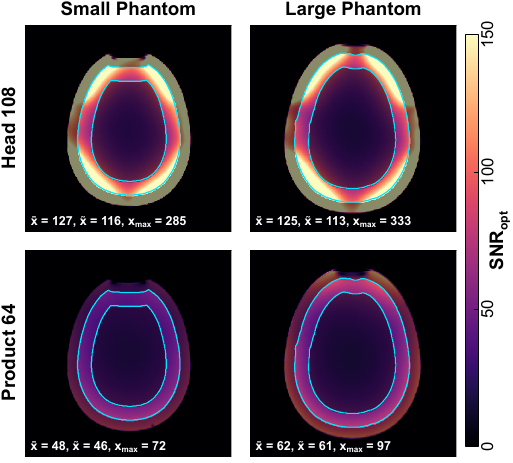}
    \caption{\CapGM}
    \label{fig:SNR_GMmeansCompare}
\end{figure}
Overall average SNR was higher in the 108-channel coil. SNR performance is demonstrated in \cref{fig:SNR_Comparison_all}. The purple column on the left shows identically placed transverse slices (30 mm from isocenter) over coils and phantom sizes, and the right column shows the same with a sagittal slice offset to the right by 20 mm. Peripheral SNR was higher in the 108-channel coil, seen in the first row, compared to the product coil seen in the second row. Mean SNR improved by factors of 2.90 and 2.19 in the transverse slices, for small and large phantoms, respectively. In the sagittal slices SNR improved by factors of 2.47 and 1.82, for small and large phantoms, respectively. Ratio maps are included in the third row; each is a ratio of the two maps above it. Again, improvement is strongest in the periphery for the 108-channel coil. The last row shows the distribution of the voxels of the SNR ratios. For the case of the transverse ratio, almost all voxels in the 108-channel coil are greater than 1, meaning improvement across almost the entire sample volume. 
\par Looking at the ratio results, a good number of the voxels in the face are below a ratio of 1; this is expected as the 108-channel coil targets mainly the cortex of the brain. The additional larger 8 face channels (face plate) were added to mitigate this effect and improve central SNR in the brain. Future iterations may seek to improve their contribution, but if made any larger, these elements may adversely affect the coil's overall performance through undesired cross-coupling.
\par At typical cortical band depths the 108-channel coil outperforms the product. \cref{fig:SNR_GMmeansCompare} compares the SNR performance at cortical depths. Averaging all SNR voxels in these grey matter bands resulted in means of 127 and 125, and medians of 116 and 113 for the 108-channel coil in the small and large head phantoms, respectively, and means of 48 and 62, and medians of 46 and 61 in the 64-channel coil, for small and large phantoms, respectively. This corresponds to an overall average SNR increase in cortex bands of 2.65$\times$ in the smaller head phantom and 2.02$\times$ in the larger phantom. The 108-channel coil had consistent (almost identical) average and median SNR at cortical depths as opposed to a $\sim$29\% difference between phantom sizes in the product coil. It is important to note that despite a difference in the ratios across head phantoms, this difference is driven by the inconsistency of the product coil. Note that the SNR is lower for the smaller phantom in the product coil.
\begin{figure}[t]
    \centering
    \includegraphics[width=0.5\linewidth]{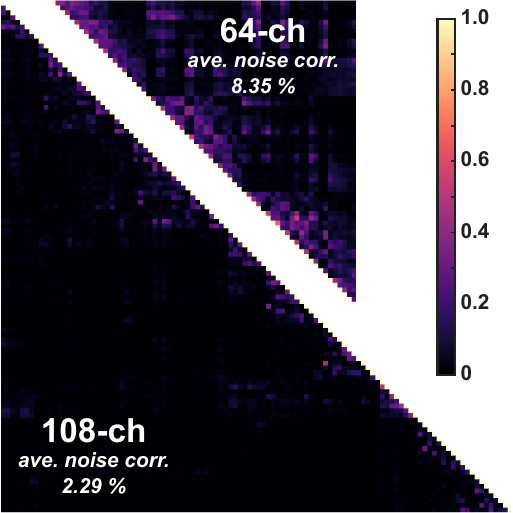}
    \caption{\CapNoise}
    \label{fig:NOISE_Comparison}
\end{figure}
\par The intra-coil channel-wise noise correlations are shown in \cref{fig:NOISE_Comparison}. Average noise correlation across all channels was measured at 8.35\% in the 64-channel and 2.29\% in the 108-channel coil. This is likely a result of the relatively small sensitivity volumes of the elements of the 108-channel coil. 
\begin{figure*}[t]
    \centerline{\includegraphics[width=\textwidth]{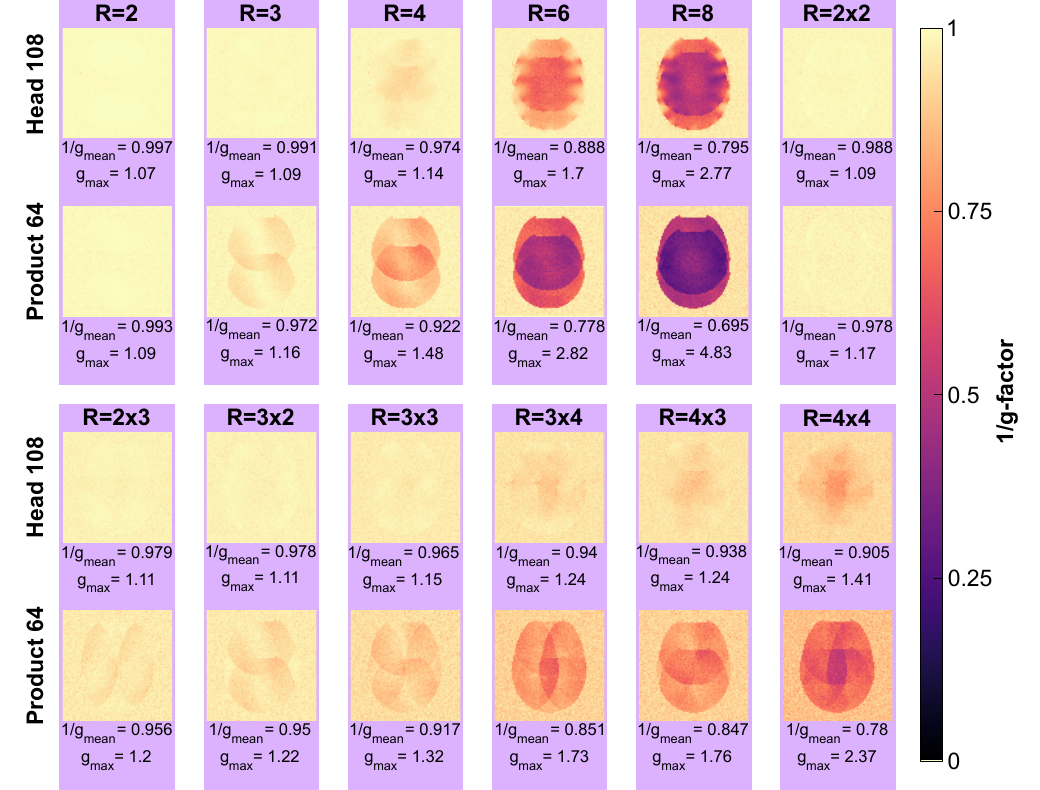}}
    \caption{\CapGfactor}
    \label{fig:GFACTOR_Comparison}
\end{figure*}
\par The full set of g-factor maps is shown in \cref{fig:GFACTOR_Comparison}, assessing acceleration factors from R=2 to R=8 in the anterior-posterior direction, and R=2$\times$2 to R=4$\times$4 in the anterior-posterior and right-left directions.  By visual inspection and comparison of the 1/g averages, the 64-channel coil's 1/g$_{mean}$ at R=3 is approximately equal to 108-channel coil's 1/g$_{mean}$ at R=4. In most cases these maps indicate that the 108-channel coil is approximately one R-factor ahead of the 64-channel and in some cases the 108-channel coil is two R-factors ahead (1/g$_{mean}$ of the product at R=6 is lower than the 108-channel coil's at R=8). 
\begin{figure}[t]
    \centerline{\includegraphics[width=0.6\linewidth]{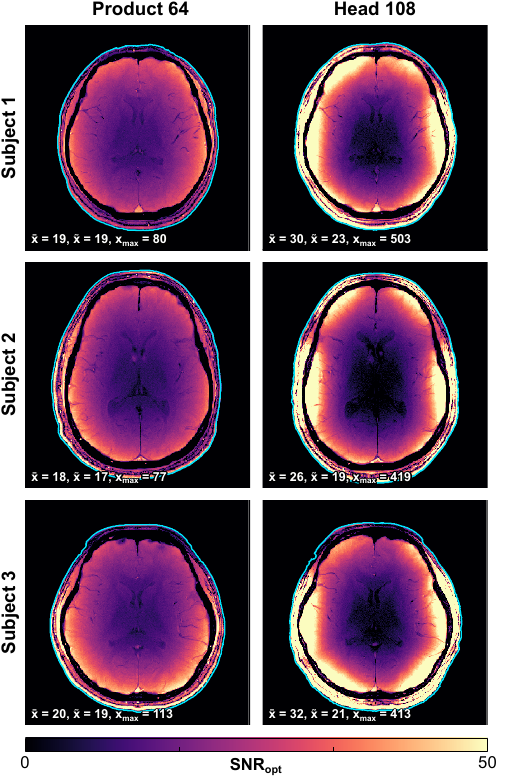}}
    \caption{\CapHumans}
    \label{fig:SNR_vsCoilvsHeadSize}
\end{figure}

\begin{figure}[t]
    \centerline{\includegraphics[width=1\linewidth]{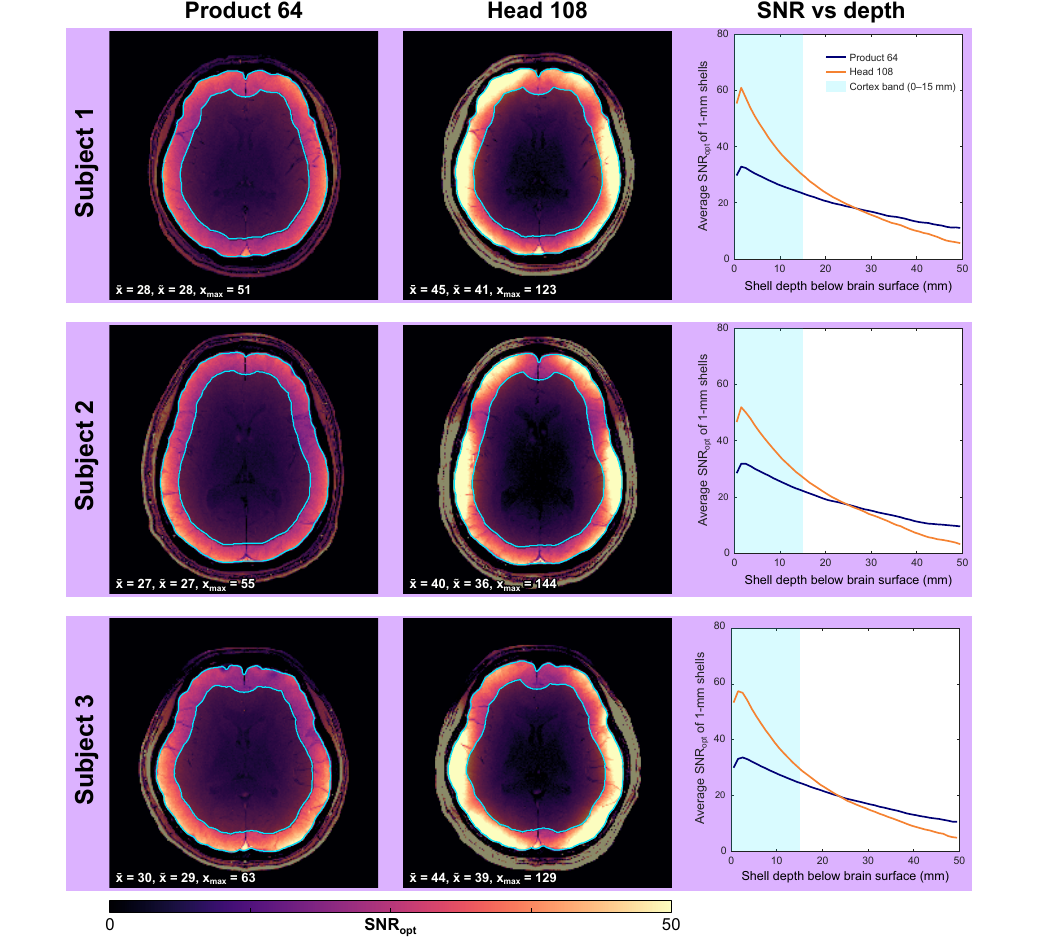}}
    \caption{\CapHumansGM}
    \label{fig:SNR_vsCoilvsHeadSize_at_GMdepths}
\end{figure}
\par A comparison of SNR in human datasets from identically positioned transverse slices is shown in \cref{fig:SNR_vsCoilvsHeadSize}. The peripheral SNR is higher in the 108-channel coil compared to the product. When the averages are compared, the 108-channel coil increased SNR by 60.5\%, 46.5\%, and 59.3\%. In the 108-channel, central SNR is lower in all volunteers, which is expected given the relative size of the elements in the 108-channel coil. Importantly, average SNR gains hold across head shapes. For instance subjects 1 and 3 are not only smaller than subject 2 but have a different shape to subject 2 as evidenced by the difference in cephalic index (see \cref{tab:subjects}), yet overall SNR gains are 55.4\%$\pm$7.8\% (mean$\pm$SD, n = 3), which suggests that the 108-channel coil can adapt not only to size but also shape.
\par Further analysis was conducted on the in vivo data to compare SNR performance in the cortex between coils and subjects. \cref{fig:SNR_vsCoilvsHeadSize_at_GMdepths} indicates that in the cortical band (0--15 mm) the 108-channel coil outperforms the product. In-band mean and median gains were +58.2\% and +46.4\%, +44.5\% and +33.3\%, and +49.8\% and +34.5\%, for subjects 1, 2, and 3, respectively. Across subjects, overall in-band average and median gains were +51\%$\pm$7\% and +38\%$\pm$7\% (mean$\pm$SD, n = 3), respectively. 

\section{Discussion}\label{sec4}

We demonstrate gains in performance when we design for equity--our coil is the first dense, deformable, shape- and size-adaptive coil, designed to not only adjust to different sizes, but to different head shapes as well. Meeting these goals resulted in an increase in SNR and acceleration performance. 

Our work was motivated by extensive prior work detailing the importance of a tight fit. Beginning with Keil and colleagues \cite{Kiel_SizeOptimized32chPediatricArrays_2011, Keil_64ch_2013} and with subsequent work on pediatric imaging, the value of size adaptation has been well documented. In previous designs, however, the coil elements were on rigid segments which prevented the coils from tightly coupling to different head shapes. This tight coupling is key to taking advantage of smaller loops and higher channel count; without the tight fit, the loading of each element would be inconsistent from one head to another, reducing the SNR gains seen here. 

The strength of this coil is at cortical depths. There is a drop in SNR at depths beyond the grey matter (deeper than 25 mm from the surface of the brain). This is not entirely unexpected, and could be mitigated in the future with a small set (4--12) of larger diameter elements, such as those in the face plate. The downside of this strategy is that it would likely increase coupling across many of the elements, hurting noise covariance and the acceleration performance.

Given the relatively small number of volunteers, a more thorough investigation should use a stratified sample of different head sizes, cephalic indices, sexes/genders, and ethnicities, to ensure that the generalizability objectives of our equitable design hold. Such a study is beyond the scope of the current work, which was to demonstrate the viability and the performance gains made from designing with shape- and size-adaptability in mind. 

An additional unanticipated benefit from the new design is that volunteers reported that their heads felt more secure from motion. Movement of the head is a serious detriment to MRI, and a number of mechanical approaches have been made to reduce or eliminate it. These can be classified into bite-bar or head-wrap types. Head-wrap type restraints involve buffering the space around the head with additional material; in most MRI facilities, foam wedges are used, while commercial systems offer vacuum bean bags or custom-made foam holders for each subject \cite{Power_FoamHeadMolds_2019}. Assessing the impact on head motion was beyond the scope of the present paper, however, the tight-fitting deformable design with threaded pistons could help with motion reduction. 

\subsection{Performance Comparison to Prior Work}
Keil and colleagues compared their 64-channel coil to a 32-channel vendor supplied coil and found in-vivo peripheral gains of 1.34$\times$ \cite{Keil_64ch_2013}. Similarly, Wiggins and colleagues compared their 96-channel to a 32-channel and reported in-vivo peripheral gains of about 1.4$\times$ \cite{Wiggins_96ch3T_2009}. Lopez Rios and colleagues' size adaptive 13-channel pediatric coil showed 1.22$\times$ gains in the cortex compared to a commercial 32-channel \cite{Nibardo2018sizeadapt13neonate}. The 108-channel vs the 64-channel product saw in-vivo mean cortical gains of 1.52$\times$. 
\par In terms of size adaptability measured in terms of SNR variability, the 108-channel coil produced a 2\% change in cortical band SNR going from a small to a large phantom, whereas the product saw a 29\% change. Yazdanbakhsh and colleagues' 7 T size-adaptive coil saw a peripheral-shell SNR change from its largest to its smallest size of +14\% \cite{yazdanbakhsh2025sizeAdapt7T}. 

\subsection{Future Improvements}    

The current 108-channel design includes gaps that mimic the cortical sutures. We made this design choice to minimize coupling between the array segments, but it does mean there is still room for improvement in the coverage of the coil, at least for larger heads.  While we originally considered multiple strategies for such ``suture'' coils, including vertical loop decoupling \cite{Soutome_VerticalLoopDecoupling_2011}, and the magnetic wall \cite{Connell_MagneticWall_2015}, the solution most compatible with our design is a flexible coil segment that bends with smaller heads but maintains the geometric overlap between adjacent coils and therefore, their minimal mutual coupling as described in our group's previous work \cite{mathieu_BowingCoils_2021}. In a future version of this design, we intend to evaluate these different options to improve the coverage of the head, specifically in regions directly under the gaps between plates where voxel-wise SNR ratio is larger than 1 but much lower than regions directly under the plates where the ratios are 3$\times$ or more. 

An important usability consideration arises with dense coils, which is that the entire housing can be bulky and potentially intimidating to the user. We went through multiple prototypes to minimize and round any sharp edges to provide for a less intimidating shape, but because of the size of the preamps and mixers required, there is still considerable bulk in the housing. Future work could seek to minimize electronics to create more working space around the coil housing for more patient-friendly (and participant-friendly) chassis design. 

\section{Conclusions}\label{sec5}

We demonstrate the gains to be made from designing with adaptability to different head shapes and sizes, and the feasibility thereof. Our dense, 108-channel coil was able to improve SNR in phantoms by over 2$\times$ and in vivo by 51\% on average at cortical depths, and be one R-factor ahead in acceleration compared to a vendor-supplied 64-channel coil. 

\bmsubsection*{Acknowledgments}
\noindent The authors acknowledge the contributions of the following people (in alphabetical order): Patrick Chen, Matthew Band, Scott King, Guangxing Li, Paule Marcoux-Valiquette, Milad Mokhtari, and Mariama Salifu; and from Siemens Healthineers: Lumeng Cui and Gerald Moran.

\bmsubsection*{Author contributions}
\noindent\textbf{William Mathieu}: conceptualization (equal), data curation, investigation, methodology (lead), software, formal analysis, visualization, writing – original draft;\\
\textbf{Charbel Matta}: methodology (supporting), writing – review and editing;\\
\textbf{Jorge Campos Pazmiño}: investigation, methodology (supporting), visualization, writing – review and editing;\\
\textbf{Evan McNabb}: methodology (supporting), writing – review and editing;\\
\textbf{Marcus J. Couch}: methodology (supporting), and writing – review and editing;\\
\textbf{Milica Popovi{\'c}}: funding acquisition, resources, supervision (equal), and writing – review and editing;\\
\textbf{Ives R. Levesque}: supervision (supporting), and writing – review and editing;\\ 
\textbf{Reza Farivar}: funding acquisition, resources (lead), conceptualization (equal), methodology, supervision (equal), and writing – review and editing.

\bmsubsection*{Financial disclosure}
\noindent This work was supported by: Mitacs Accelerate Grant IT23502 (in partnership with McGill University Health Centres (MUHC)), Mitacs Accelerate Grant IT09589 (in partnership with Siemens Healthineers and MEDTEQ+), Natural Sciences and Engineering Research Council of Canada (NSERC) Discovery Grants RGPIN-2024-06446 and RGPIN-2019-05850, and by the HGM MRI Research Platform at the Research Institute of the MUHC. In-kind support was provided by Siemens Healthineers.

\bmsubsection*{Conflict of interest}
\noindent WM and RF seek to commercialize variants of this coil. MJC is employed by Siemens Healthcare Limited.

\bmsubsection*{Data Availability Statement}
\noindent Upon reasonable request, the corresponding author can provide all phantom data and analysis code.

\bibliography{REFERENCES}%

\clearpage
\setcounter{figure}{0}
\renewcommand{\thefigure}{S\arabic{figure}}
\providecommand{\theHfigure}{}
\renewcommand{\theHfigure}{S\arabic{figure}}
\section*{Supporting Information}

\begin{figure}[h]
    \centering
    \includegraphics[width=0.85\linewidth]{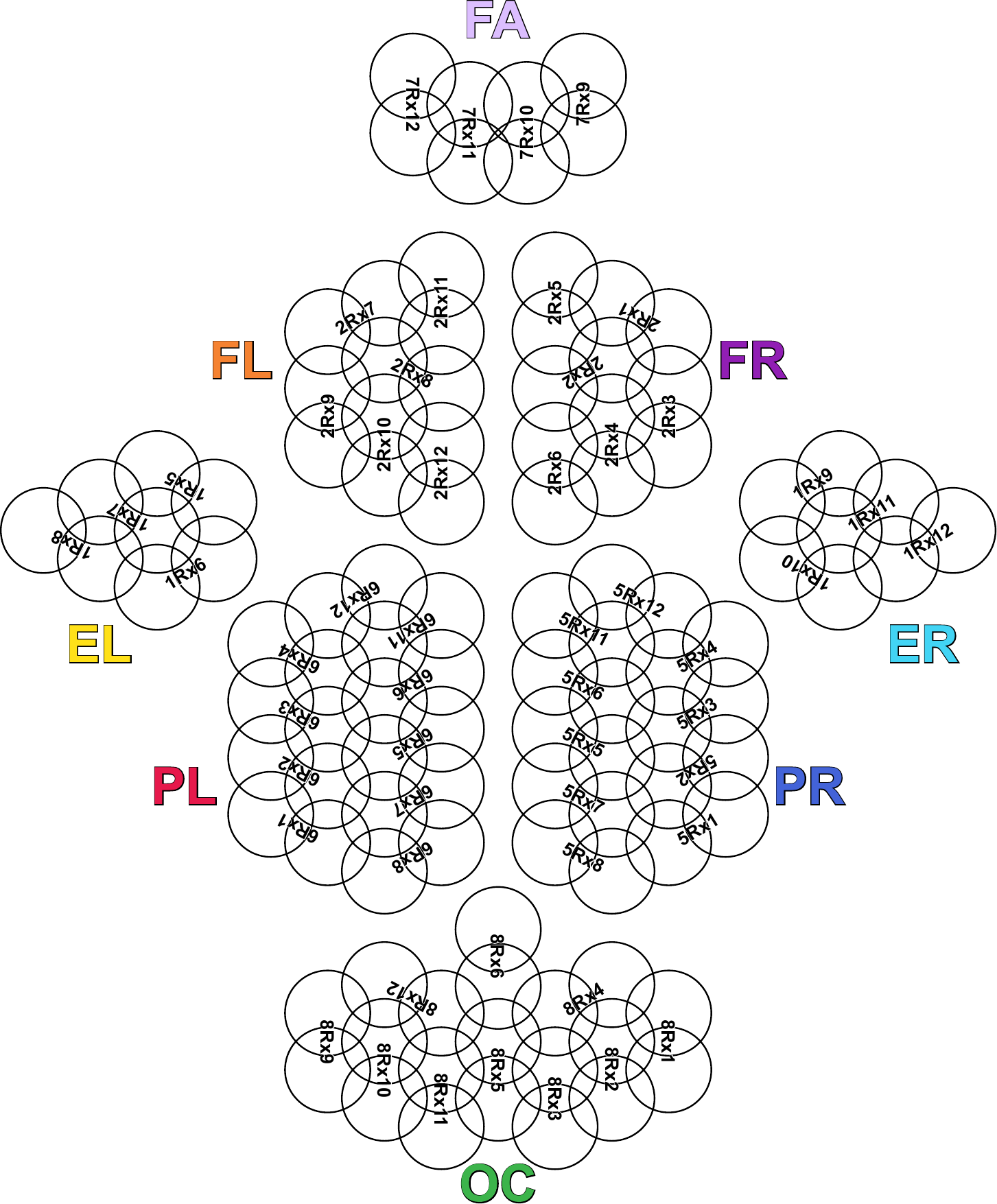}
    \caption{\CapSOne}
    \label{Sup_fig:channellayout}
\end{figure}

\begin{figure}[h]
    \centering
    \includegraphics[width=0.7\linewidth]{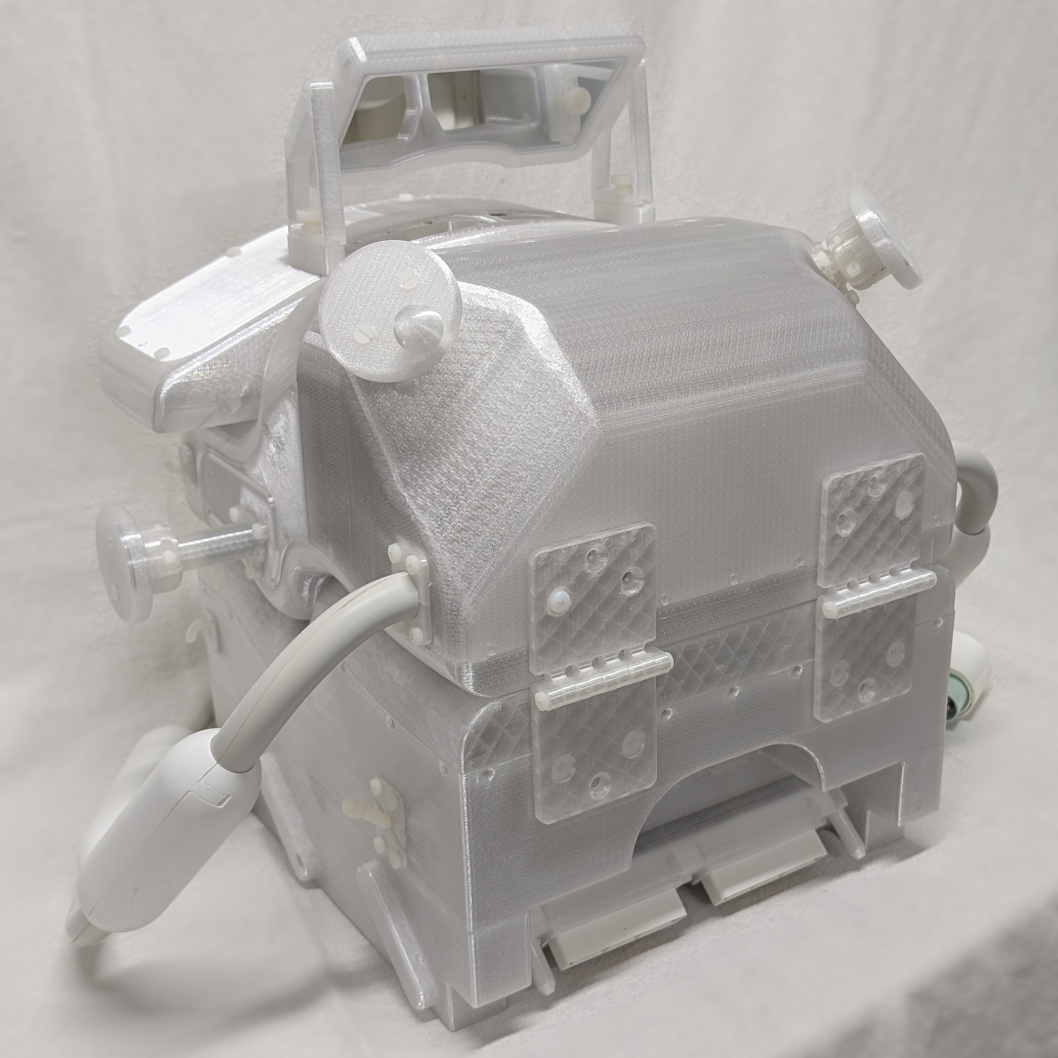}
    \caption{\CapSTwo}
    \label{Sup_fig:coilrear}
\end{figure}

\begin{figure}[h]
    \centering
    \includegraphics[width=0.5\linewidth]{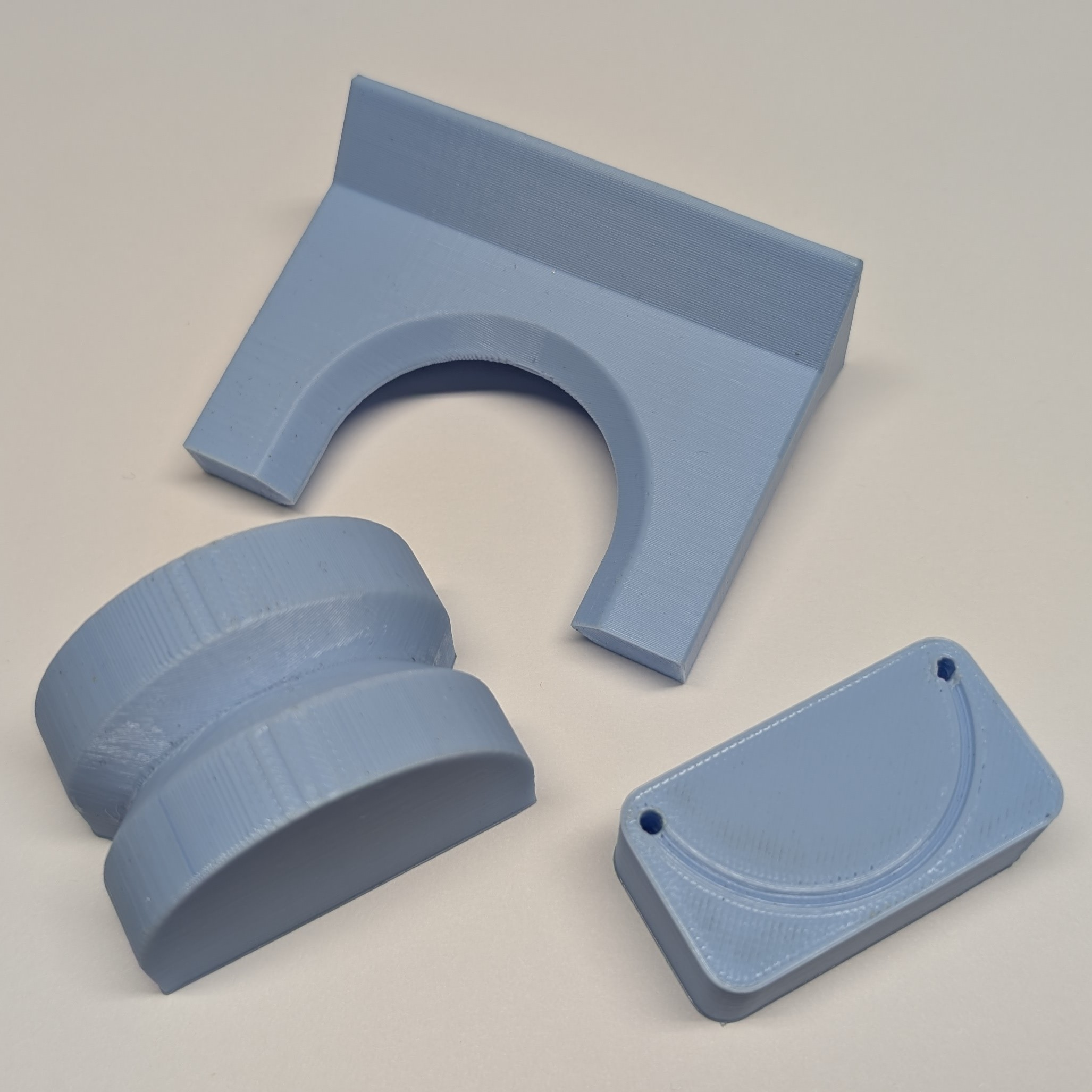}
    \caption{\CapSThree}
    \label{Sup_fig:pressmolds}
\end{figure}

\begin{figure}[h]
    \centering
    \begin{subfigure}[b]{1\textwidth}
        \centering
        \includegraphics[width=1\textwidth]{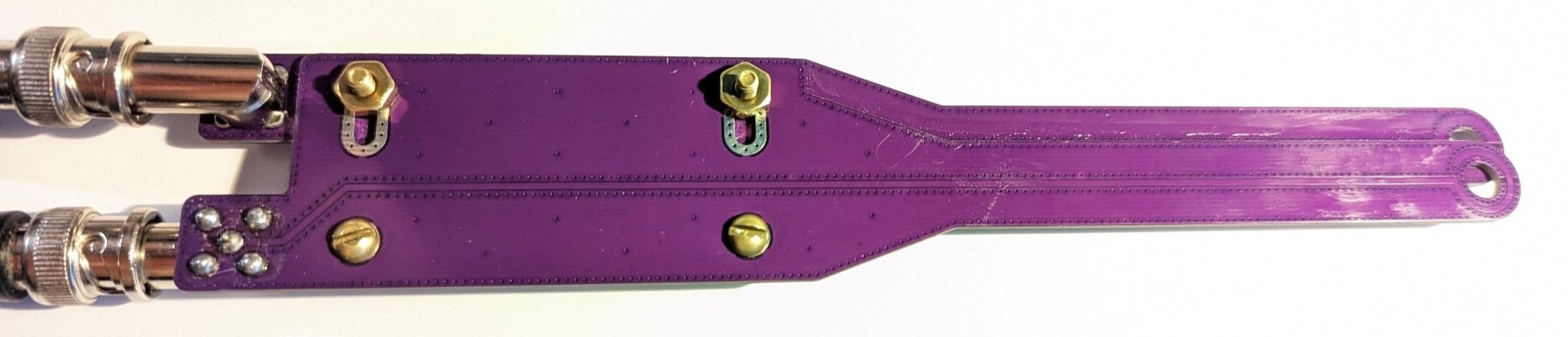}
        \caption{}
        \label{Sup_subfig:DoubleProbe1}
    \end{subfigure}
    ~
    \begin{subfigure}[b]{0.40\textwidth}
        \centering
        \includegraphics[width=1\textwidth]{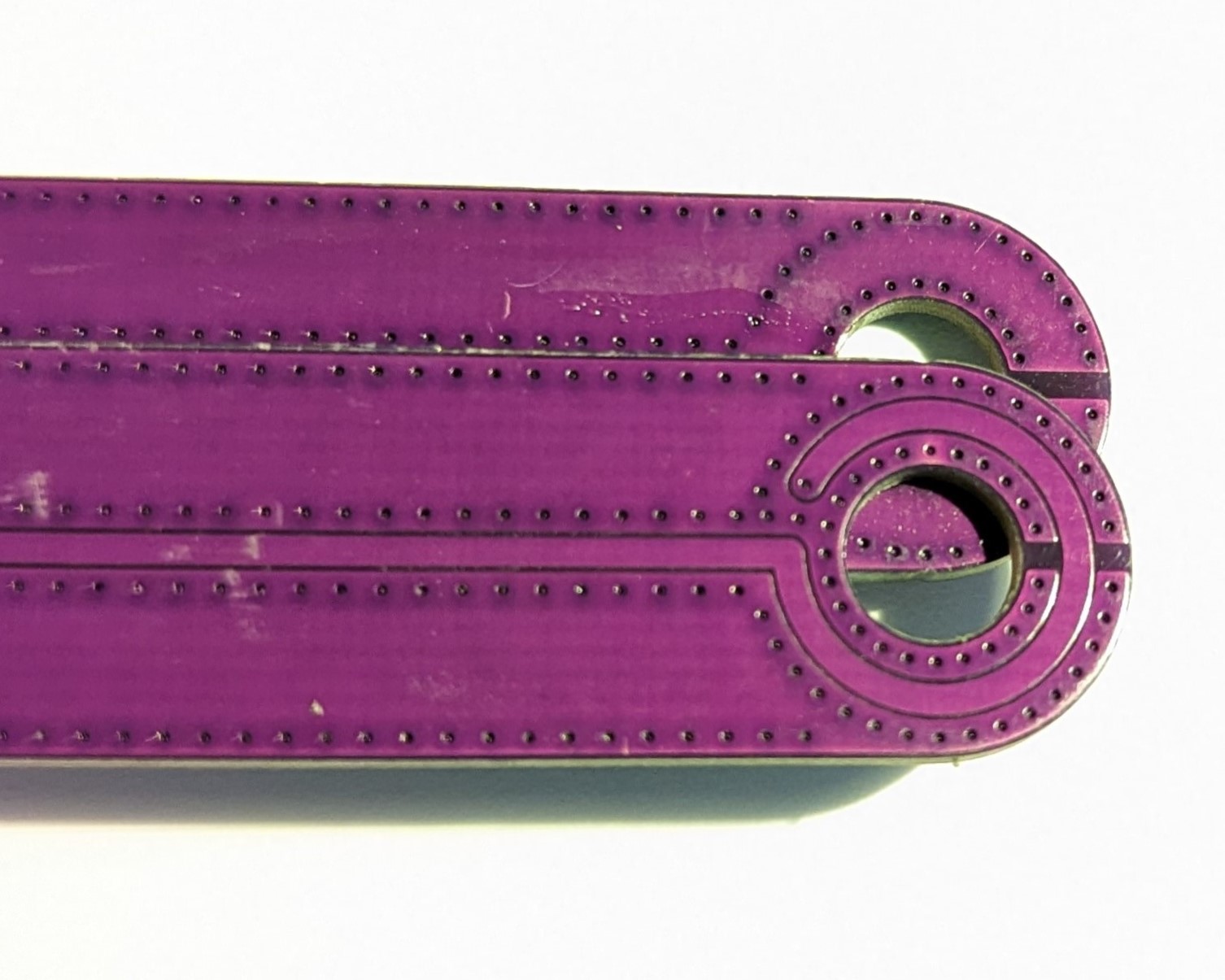}
        \caption{}
        \label{Sup_subfig:DoubleProbe2}
    \end{subfigure}
    \caption{\CapSFour}
    \label{Sup_fig:doubleprobe}
\end{figure}

\begin{figure}[h]
    \centering
    \begin{subfigure}[b]{0.48\textwidth}
        \centering
        \includegraphics[width=1\textwidth]{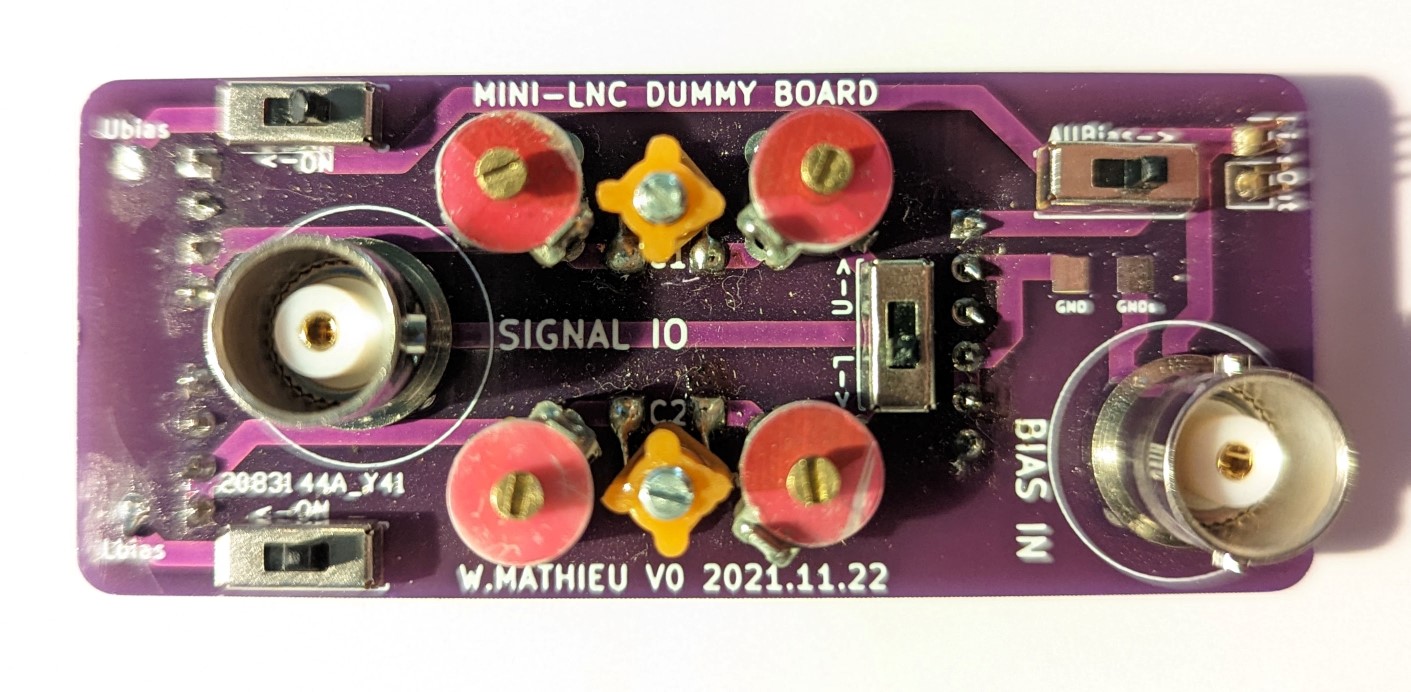}
        \caption{}
        \label{Sup_subfig:Dummy1}
    \end{subfigure}
    ~
    \begin{subfigure}[b]{0.48\textwidth}
        \centering
        \includegraphics[width=1\textwidth]{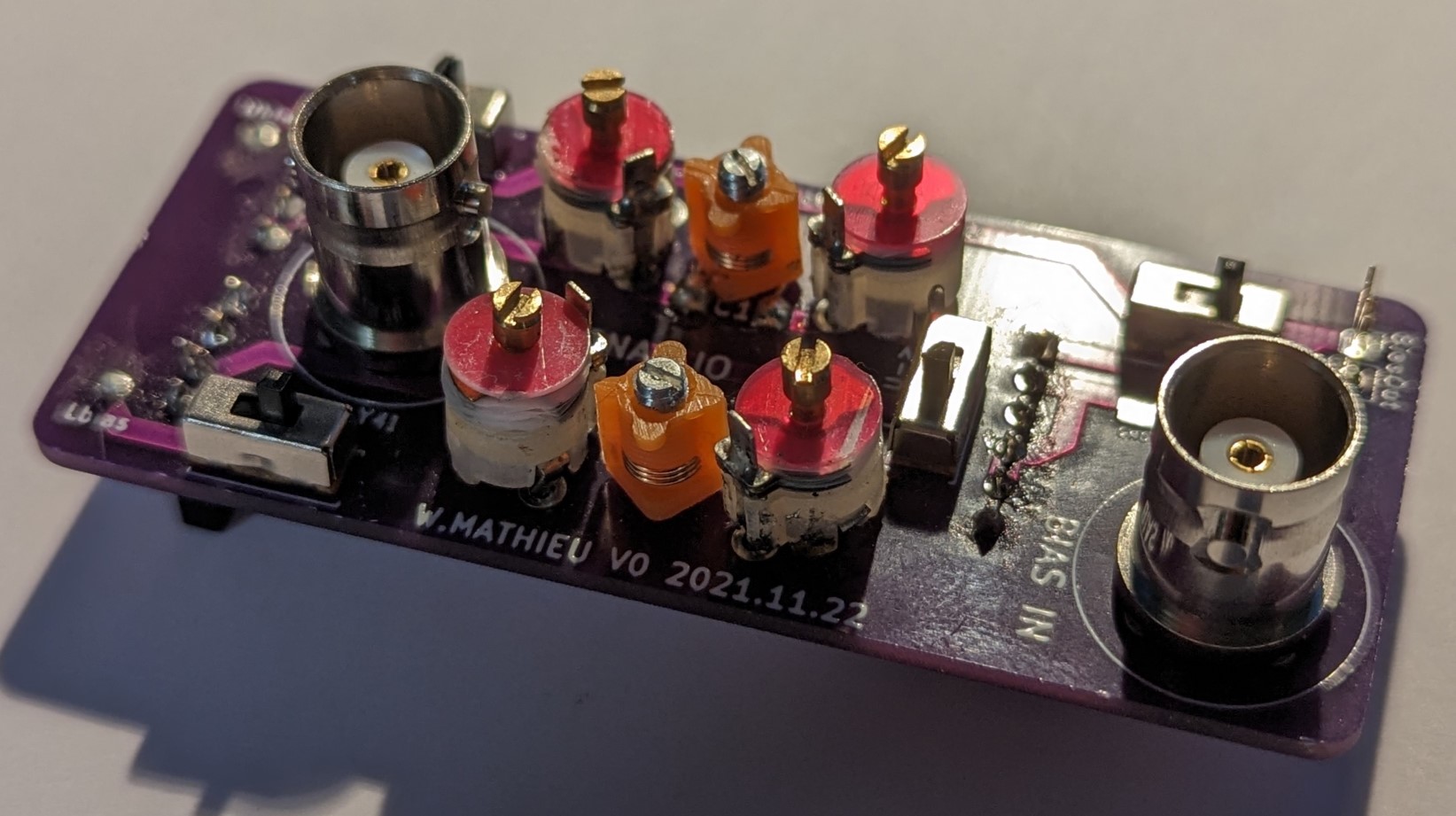}
        \caption{}
        \label{Sup_subfig:Dummy2}
    \end{subfigure}
    \caption{\CapSFive}
    \label{Sup_fig:dummy}
\end{figure}

\begin{figure}[h]
    \centering
    \includegraphics[width=0.8\linewidth]{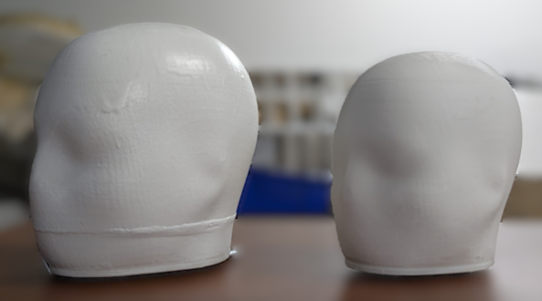}
    \caption{\CapSSix}
    \label{Sup_fig:AnthroPhantoms}
\end{figure}

\clearpage\addtocounter{page}{-1}

\end{document}